\documentclass[fleqn,usenatbib,useAMS]{mnras}
\usepackage{graphicx}
\usepackage{amsmath}
\usepackage{amssymb}
\usepackage{comment}
\usepackage{subfigure}
\usepackage{xspace}
\newcommand{\vek}[1]{\mathbf{#1}}

\newcommand{\cm}{\,\ifmmode{{\mathrm{cm}}}\else cm\fi}

\newcommand{\kms}{\ensuremath{\,\mathrm{km\,s^{-1}}}}
\newcommand{\lya}{Ly\ensuremath{\alpha}\xspace}

\newcommand{\tautot}{\tau_0}

\newcommand{\fc}{f_{\mathrm{c}}}
\newcommand{\taucl}{\tau_{\mathrm{cl}}}

\providecommand{\mnras}{MNRAS}
\providecommand{\apj}{ApJ}
\providecommand{\apjl}{ApJL}
\providecommand{\aap}{A\&A}
\providecommand{\pasa}{PASA}
\usepackage[T1]{fontenc}
\usepackage{ae,aecompl}
\usepackage{newtxtext,newtxmath}
\title[Fast Ly$\alpha$ transfer]{Fast Lyman-$\alpha$ Radiative Transfer through Multiphase Media}
\author[Liang, Gronke \& Oh]{
Naixin Liang$^{1}$\thanks{E-mail: naixin@ucsb.edu}, Max Gronke$^{2}$ and S. Peng Oh$^{1}$
\\
$^{1}$Department of Physics, University of California, Santa Barbara, CA 93106, USA\\
$^{2}$Zentrum für Astronomie der Universität Heidelberg, Astronomisches Rechen-Institut, Mönchhofstr. 12-14, 69120 Heidelberg, Germany\\
}
\begin{document}
\label{firstpage}
\maketitle
\begin{abstract}
The Lyman-$\alpha$ (Ly$\alpha$) line is a powerful probe of gas in and around galaxies. Modeling it requires radiative transfer calculations that follow many resonant scatterings in optically thick media.
Core skipping methods accelerate the calculation by removing near-line-center scatterings but lose the radiation properties inside dense gas.
We develop a coarse-grained approach that replaces transport through a dense clump or cell with a single draw from a collection of photon-crossing outcomes generated by exact Monte Carlo calculations.
Each draw jointly samples a photon's exit frequency, direction, position, trapping time, and can also return its scattering count. Chaining these draws with free flights between them reproduces emergent spectra and escape-time distributions in idealized clump models, including the reflection--transmission split, with speedups of $10^{2}$--$10^{4}$.
The method also extends to gridded hydrodynamic simulations, where individual cold, optically thick cells are treated as kernel elements and optically thin cells are crossed with exact delta tracking. It reproduces the emergent spectra and escape-time distributions in both turbulent multiphase boxes and a cosmological halo. In the boxes, it also recovers momentum deposition in cold gas, running $40$--$100$ times faster. In the halo, it reproduces the surface-brightness profile while running about $400$ times faster. For isolated clumps, the speedup scales approximately as $\tau_0^{0.3}$, where $\tau_0$ is the line-center optical depth of an individual structure. In clump fields, the speedup  is nearly independent of covering factor at fixed $\tau_0$. At fixed optical depth, clump surface geometry changes the line-center response, suggesting unresolved structure can affect \lya\ profiles.
\end{abstract}

\section{Introduction}
\label{sec:intro}

The Lyman-$\alpha$ (\lya) line of neutral hydrogen is one of the brightest emission lines from galaxies and an important probe of gas in the interstellar and circumgalactic media (ISM and CGM) \citep{Dijkstra2014,Steidel2010}. It is widely used to identify distant galaxies \citep{Ouchi2020}, trace extended gaseous halos and nebulae \citep{Cantalupo2014,Wisotzki2016}, and study galaxies well into the epoch of reionization \citep{Saxena2024}. At these high redshifts, where intergalactic absorption prevents direct measurements of escaping Lyman-continuum (LyC) radiation, \lya\ line properties provide an indirect diagnostic of ionizing escape \citep{Verhamme2015,Izotov2018,Flury2022}. Yet interpreting \lya\ observations is challenging: unlike non-resonant emission lines, the observed radiation is shaped not only by its production, but also by the complex transport it undergoes before escaping.

\lya\ photons scatter resonantly from neutral hydrogen, changing direction and frequency many times before escape. Their transport is therefore a coupled random walk in space and frequency \citep{Adams1972,Harrington1973,Neufeld1990}. In optically thick gas, excursions into the line wings allow photons to travel much farther between scatterings. For a static, homogeneous slab, the mean number of scatterings scales as $\tau_0$, while the frequency offsets of the emergent peaks scale as $(a_{\rm v}\tau_0)^{1/3}$ in the wing-diffusion limit, where $\tau_0$ is the line-center optical depth from the slab mid-plane to its surface and $a_{\rm v}$ is the Voigt parameter \citep{Adams1972,Harrington1973,Neufeld1990}. In more general geometries, the emergent spectrum depends on the neutral-hydrogen column density, gas velocities, dust content, and spatial structure of the medium \citep{Verhamme2006,Laursen2009,Hansen2006,Gronke2016}.

The large number of scatterings makes accurate \lya\ radiative transfer computationally expensive. Monte Carlo calculations follow photons from one scattering to the next, sampling the velocity of the interacting atom and the resulting redistribution of photon frequency and direction \citep{ZhengMiralda2002,Verhamme2006,Laursen2009,Smith2015}. A photon traversing optically thick gas can undergo $10^5$--$10^6$ scatterings before escaping. A widely used acceleration technique is \emph{core skipping}, which bypasses repeated near-line-center scatterings by shifting photons into the line wings \citep[e.g.][]{AveryHouse1968,Ahn2002,Laursen2009,Smith2015}. This can substantially reduce the computational cost while preserving the emergent spectrum in many applications. Other acceleration methods, such as resonant discrete-diffusion Monte Carlo (rDDMC), replace repeated scatterings with diffusion in space and frequency \citep{Smith2018}.

However, reproducing the emergent spectrum is not always sufficient. The scatterings omitted by core skipping contribute to the photon's residence time, accumulated path length, and momentum exchange with the gas. They also determine the scattering rate within the medium. These quantities are needed to calculate the radiation energy density, radiation pressure, and radiative excitation of hydrogen, but cannot generally be reconstructed directly from core-skipped trajectories \citep{Lorinc2025}. For example, trapped \lya\ radiation can exert substantial pressure on neutral gas \citep{Smith2017,Kimm2018}, and scattered \lya\ photons can photodissociate molecules \citep{BethellBergin2011}. The scattering rate also controls \lya\ pumping, which helps set the 21-cm spin temperature of neutral hydrogen \citep{Wouthuysen1952,Field1958,Semelin2007,ChuzhoyZheng2007,SeonKim2020} and can populate the $n=2$ level in dense gas, such as pristine gas collapsing directly into a massive black hole \citep{Dijkstra2016}. This pumping may also matter for little red dots (LRDs), compact red sources identified by \emph{JWST} \citep{Greene2024,Matthee2024,Kocevski2025}. Their Balmer spectral features may arise from a large hydrogen $n=2$ population in dense gas, maintained by collisions or \lya\ pumping \citep{InayoshiMaiolino2025,Ji2025}. Distinguishing these possibilities requires information about the radiation field inside the gas, not merely the escaping photons.

A further challenge arises from the multiphase structure of the ISM and CGM. Homogeneous expanding-shell models can successfully reproduce observed \lya\ profiles \citep[e.g.][]{Verhamme2006}, but their inferred physical parameters need not correspond to those of the underlying multiphase gas \citep{GronkeDijkstra2016}. Early models of clumpy media, on the other hand, often struggled to reproduce the observed spectra \citep{Duval2014,GronkeDijkstra2016}. \citet{Gronke2016} showed that clumpy gas can approach the behavior of a homogeneous medium when the covering factor $\fc$, the mean number of clumps intersected along a sightline, becomes sufficiently large. At low $\fc$, photons mainly reflect from optically thick clump surfaces. At high $\fc$, repeated encounters shift photons into the line wings, allowing them to penetrate and eventually cross individual clumps. This \emph{mirror-to-window} transition may be relevant to gas fragmented into many small cloudlets \citep{McCourt2016}. Clumping can also reduce the polarization of the escaping radiation, since scattering off clump surfaces makes the radiation more isotropic at the last scattering \citep{Chang2023}. Core skipping can let photons cross optically thick clumps that would otherwise reflect them (\S\ref{sec:whydraw}), so in multiphase gas it may fail to reproduce even the emergent spectrum \citep{GronkeDijkstra2014}.

A natural way to accelerate Ly$\alpha$ transfer is to replace the many scatterings within an optically thick clump by a single effective interaction. This was the coarse-graining approach of \citet{Hansen2006}, who treated optically thick clumps as scattering particles, using Monte Carlo calculations to determine their effective angular and frequency redistribution. Their method greatly reduced the computational cost, but assumed opaque clumps: photons were reflected or absorbed, not transmitted. It also did not retain the joint distribution of exit properties and internal quantities such as residence time and scattering count.

The same principle underlies coarse-grained stochastic transport: rather than follow every microscopic interaction, one tracks how far particles travel and how much time they spend between successive events \citep{MontrollWeiss1965}. We recently used this approach to study cosmic-ray transport through heterogeneous media \citep{LiangOh2026}. This motivated us to revisit the coarse-graining method of \citet{Hansen2006} for Ly$\alpha$, relaxing its approximations and retaining more information about what happens to photons inside optically thick gas.

Here we develop a method that replaces the scattering history of a photon inside a clump with a single draw from a precomputed distribution of crossing outcomes. For each incident photon state, we use exact Monte Carlo calculations with \textsc{colt} \citep{Smith2015} to determine where, in what direction, and at what frequency the photon leaves the clump, together with how long it spent inside and how often it scattered. We store these quantities jointly, preserving their correlations. The exit state determines the photon's subsequent propagation, while the accumulated path length and scattering count provide information about the radiation within the gas. By chaining these draws with free flights between structures, we extend the approach to finite-optical-depth clumps, including both reflection and transmission, and to individual cells of hydrodynamic simulations.

We test the method on slabs, spheres, and fields of clumps. We then apply it to individual cells in hydrodynamic simulations. In two turbulent multiphase boxes and a cosmological halo, the method reproduces emergent spectra and escape times while running $40$--$400$ times faster than exact transport. It also recovers the path length accumulated in cold gas and, in the turbulent boxes, the momentum deposited there. Scattering counts are somewhat less accurate, particularly in individual cells. We discuss these limitations and the sensitivity of Ly$\alpha$ transport to clump surface geometry.

The paper is organized as follows. In \S\ref{sec:method}, we construct the crossing kernels and describe their application to clump fields and simulation grids. In \S\ref{sec:results}, we validate the method against exact Monte Carlo calculations and measure its accuracy and speedup. In \S\ref{sec:discussion}, we discuss its applications to internal radiation quantities and \lya\ pumping, the effects of clump surface structure, and the limitations of the present implementation. We summarize our conclusions in \S\ref{sec:conclusions}.

\section{Method}
\label{sec:method}
\subsection{\lya\ scattering}
\label{sec:basics}
\begin{figure*}
    \centering
    \includegraphics[width=0.55\linewidth]{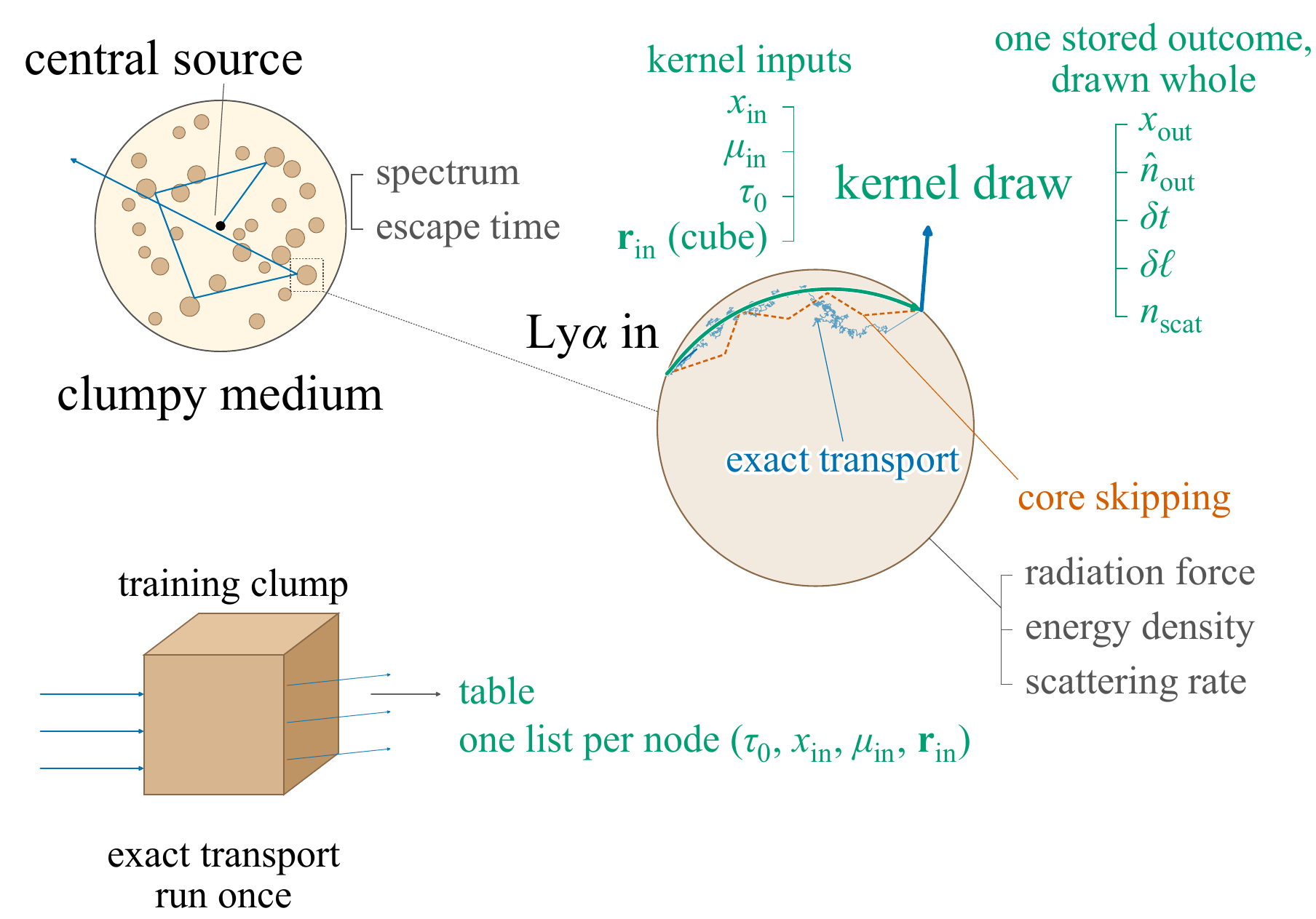}
    \caption{Schematic of the kernel method for a central source in a clumpy medium. Exact \lya\ transport is used to build a table of crossing outcomes. For each set of entry parameters ($x_{\rm in}$, $\mu_{\rm in}$, $\tau_0$, and for cubes the binned entry position $\mathbf{r}_{\rm in}$), each stored row contains the exit frequency, direction, trapping time, displacement, and scattering count where available.}
    \label{fig:method_schematic}
\end{figure*}
We first review the aspects of \lya\ scattering needed for our kernel method. The probability that a photon scatters depends strongly on its frequency relative to line center: photons near resonance have short mean free paths, while photons in the line wings can travel much further. We first describe this frequency dependence and then summarize how Monte Carlo transport follows individual scattering events.
To describe how far a photon is from resonance, we express its frequency offset from line center in units of the thermal Doppler width:
\begin{equation}
x \equiv \frac{\nu-\nu_0}{\Delta\nu_{\rm D}}, \qquad \Delta\nu_{\rm D} = \frac{v_{\rm th}}{c}\,\nu_0, \qquad v_{\rm th} = \left(\frac{2k_{\rm B}T}{m_{\rm H}}\right)^{1/2},
\end{equation}
where $\nu_0 = 2.466\times10^{15}$~Hz is the \lya\ line center frequency, $\Delta\nu_{\rm D}$ is the Doppler width, and $v_{\rm th} = 12.8\,(T/10^4\,{\rm K})^{1/2}~{\rm km\,s^{-1}}$ is the thermal velocity of hydrogen at temperature $T$. The distance a photon travels before scattering depends on the cross section, which varies strongly with frequency. We write this cross section as $\sigma(x) = \sigma_0 H(a_{\rm v},x)$, where $\sigma_0 = 5.9\times10^{-14}\,(T/10^4\,{\rm K})^{-1/2}~{\rm cm^2}$ is its line-center value, $H$ is the Voigt function, and $a_{\rm v} = 4.7\times10^{-4}\,(T/10^4\,{\rm K})^{-1/2}$ is the ratio of the natural width to twice the Doppler width. A column $N_{\rm HI}$ of neutral hydrogen therefore has optical depth
\begin{equation}
\tau(x) = \tau_0\,H(a_{\rm v},x), \qquad \tau_0 = \sigma_0 N_{\rm HI}.
\end{equation}
Near line center, $H \approx e^{-x^2}$, while in the wings ($|x| \gtrsim 3$), $H \approx a_{\rm v}/(\sqrt{\pi}\,x^2)$. The optical depth therefore decreases as a photon moves into the wings. Even a gas column that is optically thick at line center can become transparent to photons at sufficiently large frequency offsets.

A Monte Carlo code follows each photon from one scattering to the next. The optical depth to the next scattering, $\tau_{\rm draw}$, is sampled from the exponential distribution $p(\tau_{\rm draw})=e^{-\tau_{\rm draw}}$ for $\tau_{\rm draw}\geq 0$. The photon then propagates until the optical depth accumulated along its path reaches $\tau_{\rm draw}$. At the scattering location, the velocity $\mathbf{u}$ of the interacting atom, in units of $v_{\rm th}$, is drawn from the thermal distribution, accounting for the fact that the probability of scattering depends on the photon frequency in the atom's rest frame, $x_{\rm in}-\mathbf{u}\cdot\hat{\mathbf n}_{\rm in}$. The photon is then scattered into a new direction $\hat{\mathbf n}_{\rm out}$. Neglecting recoil, its outgoing frequency in the gas rest frame is
\begin{equation}
x_{\rm out} = x_{\rm in} - \mathbf{u}\cdot\hat{\mathbf n}_{\rm in} + \mathbf{u}\cdot\hat{\mathbf n}_{\rm out},
\label{eq:freq-transform}
\end{equation}
This redistribution is sampled at every scattering. Most scatterings keep a photon near line center, so in optically thick gas a photon scatters many times before it reaches the wings and escapes. Our kernel replaces that whole sequence inside a clump with one draw.

\subsection{Building the kernel}
\label{sec:kernel}
Our kernel describes the entire passage of a photon through a uniform, optically thick structure, from entry to exit. We refer to such a structure as a ``clump''. In this paper, we study spherical and slab-like clumps in idealized models, and single cubic cells of a simulation grid (\S\ref{sec:cube}). The same idea applies to other shapes.

\begin{table*}
\centering
\caption{The three kernel tables. Each stored state contains the exit frequency, direction, trapping time $\delta t$, and lateral displacement $\delta\ell$ (for the cube, also the exit face). The sphere and cube tables also store the scattering count $n_{\rm scat}$.}
\label{tab:kernels}
\begin{tabular}{lp{4.6cm}p{3.7cm}p{4.3cm}}
\hline
 & Sphere & Slab & Cube (grid cell) \\
\hline
$\tau_0$ definition & center to surface & center to face & across the cell \\
Inputs & $x_{\rm in}$, $b$; $\mu_{\rm in}=\sqrt{1-b^2}$ & $x_{\rm in}$, $\mu_{\rm in}$ & $x_{\rm in}$, $\mu_{\rm in}$, entry position ($6\times6$ bins) \\
Entry sampling & beam at fixed $b$ & fixed entry point & uniform over entry face \\
$\tau_0$ nodes & $10^3$, 1967, 5900, $10^4$, $1.97\times10^4$, $2.95\times10^4$, $5.9\times10^4$, $10^5$, $5.9\times10^5$ & $10^2$, $10^3$, $10^4$, $2.95\times10^4$, $5\times10^4$, $10^5$, $10^6$ & 1, 10, $10^2$, $10^3$, $10^4$, $3\times10^4$, $10^5$, $10^6$ \\
Angle nodes & $b=0.1$, 0.3, 0.5, 0.7, 0.9 & $\mu_{\rm in}=0.1$, 0.3, 0.5, 0.7, 1.0 & $\mu_{\rm in}=0.1$, 0.3, 0.5, 0.7, 0.98 \\
$x_{\rm in}$ grid & 14 nodes to 24; 21 at $5.9\times10^4$ and 35 to 40 at $10^5$ & 6--20 nodes & 24 nodes to 20 \\
Median rows/node & $1.4\times10^4$ & $3.0\times10^4$ & $3.3\times10^3$--$2.9\times10^4$ \\
\hline
\end{tabular}
\end{table*}

The kernel stores the outcome of a photon crossing through a clump: its exit position, frequency, direction, and the time it spends inside. The sphere and cube tables also record the number of scatterings. The table is a grid over the clump optical depth and the photon's entry frequency and angle (impact parameter for spheres), and, for cubes, the entry position on the face. At each node, it stores the outcomes of thousands of photons followed with exact \textsc{colt} transport, one row per photon that scatters at least once. Each row records the exit frequency, direction, trapping time, and displacement (for cubes, also the exit face), as well as the scattering count for spheres and cubes. The slab table omits the count because our slab tests do not use it. The training runs record it, so it can be added without new calculations. A kernel draw selects one complete row from the nearest node, preserving correlations among the outputs. Photons that cross without scattering are handled analytically. Since this response depends only on the clump and the entry state, the table can be reused at every encounter. The definition of $\tau_0$ and the entry variables depend on the geometry. For example, for a sphere, from rotational symmetry, the impact parameter $b$ encodes all relevant geometry.

The kernel therefore samples the joint distribution of exit properties for a given photon entry state and clump optical depth:
\begin{equation}
K\!\left(\,x_{\rm out},\,\hat n_{\rm out},\,\delta t,\,\delta \ell,\,n_{\rm scat}
\;\middle|\; x_{\rm in},\,\mu_{\rm in},\,\tau_0\right).
\label{eq:kernel}
\end{equation}
The outputs are the exit frequency $x_{\rm out}$, the exit direction $\hat{\mathbf n}_{\rm out}$, the exit point relative to the entry point, $\delta\ell$, the trapping time $\delta t$, the photon's path length inside the clump divided by $c$, and for the sphere and cube tables, the number of scatterings $n_{\rm scat}$. For spheres and slabs, the exit direction also tells whether the photon is reflected or transmitted: it is reflected if it leaves moving back against its entry direction, $\hat{\mathbf n}_{\rm out}\cdot\hat{\mathbf n}_{\rm in}<0$. For a cube, the exit point also fixes the face through which the photon leaves. The inputs are the entry frequency $x_{\rm in}$, the entry angle $\mu_{\rm in}$ and the clump optical depth $\tau_0$. The cube table also bins the entry position $\mathbf{r}_{\rm in}$ on the face. Table~\ref{tab:kernels} summarizes these definitions and the grids used for each geometry.

Figure~\ref{fig:method_schematic} illustrates the basic idea: the full scattering history inside a clump is replaced by a single draw from a precomputed kernel that returns the photon exit state. We build all three tables with \textsc{colt} \citep{Smith2015}. 
All tables are built at $T=10^4$~K, so $a_{\rm v}=4.7\times10^{-4}$.\footnote{For this proof-of-concept paper we use one fixed temperature for simplicity. The method generalizes by building tables at other temperatures, at the cost of more training runs (\S\ref{subsec:limit}).} 

For each combination of clump optical depth, entry frequency, and angle (Table~\ref{tab:kernels}), we generate the training outcomes as follows. For cubes, photons are injected uniformly over the entry face, and the stored outcomes are grouped into entry-position bins, which form an additional node coordinate.
\begin{enumerate}
\item Take a uniform clump (slab, sphere or cube) with that optical depth, at $T=10^{4}$~K.
\item Send $N$ photons into it at that frequency and angle (for a cube, uniformly over the entry face).
\item Follow each photon with exact Monte Carlo transport until it leaves the clump.
\item For each photon that scatters at least once, record its exit point relative to the entry point $\delta\ell$ (for a cube, also its exit face), its exit frequency $x_{\rm out}$ and direction $\hat{\mathbf n}_{\rm out}$, its trapping time $\delta t$ and, for spheres and cubes, its number of scatterings $n_{\rm scat}$, as one row. A row is therefore one possible set of outcomes, given a set of photon entry parameters.
\item Keep the rows together as the list of possible outcome for this node. Photons that cross without scattering are not stored; their probability is computed analytically at run time.
\end{enumerate}

Table~\ref{tab:kernels} lists the grids. The range of $x_{\rm in}$ is chosen to cover the relevant entry frequencies. In the moving-clump calculations, bulk motion shifts the entry frequency, so the sphere block at $\tau_0=10^5$ extends to $x_{\rm in}=40$. The frequency spacing is finest near the core--wing transition, where the exit distribution changes most rapidly with entry frequency. The sphere block uses $\Delta x=0.5$ below $x_{\rm in}=4$, $\Delta x=1.0$ up to 20, and $\Delta x=2.0$ up to 40. The slab block at $\tau_0=2.95\times10^4$, used in the aperture problem, uses $\Delta x=0.25$ over $0\le x_{\rm in}\le4$.

We tested the sensitivity to grid resolution in \S\ref{sec:amg24}. Increasing the slab table from 70 to 260 nodes changes the aperture flux ratio by at most $0.7\%$, within the counting uncertainty of the exact calculation. Appendix~\ref{app:accuracy} separately examines the accuracy of the cube kernel between table nodes. For optically thin far-wing encounters, passage through the clump is calculated analytically. Otherwise, the method draws one stored exit state from the nearest table node.

This method extends \citet{Hansen2006}, which assumed that all clump scatterings reduced to planar reflection. Instead, our method applies to clumps with finite $\tautot$ and allows for both reflection and transmission. 
A reflected photon exits from the side it entered, while a transmitted photon exits from the opposite side and continues through the interclump medium. 
When the clump is sufficiently optically thick that transmission is negligible, the method reduces to the kernel of \citet{Hansen2006}.

We keep the lookup simple. Each clump is uniform, the table has only a few input axes, and a draw takes the nearest node and picks one stored row at random, with no interpolation or fitted distributions. Every draw is therefore a complete outcome of exact transport, so the correlations among the exit quantities are kept exactly, and a draw costs about as much as a single scattering (\S\ref{sec:speedup}). The price is that a draw represents the nearest node rather than the photon's exact entry state. We test this by refining the table, as above, and discuss its effect on the scattering count in \S\ref{subsec:limit}. 
The implementation is deliberately kept simple: all timings in this paper are single-threaded. We discuss possible extensions and refinements of the method in \S\ref{subsec:limit}.

For the core skipping comparison in \S\ref{sec:whydraw}, we also construct a separate core-visit kernel. Instead of replacing a clump crossing, it replaces the scatterings of a photon from its entry into the line core, $|x|<3$, until it returns to the wing. We record these core visits in an exact \textsc{colt} run of the same uniform medium and tabulate, at the end of each visit, the photon's frequency $x_{\rm out}$, direction $\hat{\mathbf n}_{\rm out}$, displacement $\delta\ell$ and trapping time $\delta t$, grouped by the frequency at which the photon entered the core. During the accelerated calculation, each core visit is replaced by one draw from the group matching the photon's entry frequency. The photon moves a distance $\delta\ell$ along $\hat{\mathbf n}_{\rm out}$, leaves the core with frequency $x_{\rm out}$, and advances by $\delta t$. The path length $c\,\delta t$ is added to the radiation energy density of the cell in which the visit began. Near the surface of the gas, where a core visit may not finish inside the medium, scatterings are followed exactly (Table~\ref{tab:delay}). Wing scatterings are always followed exactly.

\subsection{Chaining the clumps}
\label{sec:driver}
The transport algorithm (we refer to it as the ``driver") follows photons through a field of clumps by alternating between straight-line propagation through the inter-clump medium and a kernel sample at each clump encounter.

For each photon:
\begin{enumerate}
\item Start it at the source and fly it in a straight line to the next structure, a clump in a clump field or the next cell on a grid, shifting its frequency into that structure's rest frame (\S\ref{sec:moving}). \footnote{On a grid, a photon emitted inside a cold, optically thick cell is followed scattering by scattering until it leaves that cell. The kernel is used only when a photon enters a cold cell through one of its faces.}
\item If the structure is cold and optically thick, compute the probability that the photon crosses it without scattering from the optical depth along its path at its frequency, $e^{-\tau(x)}$. If it crosses, move it straight through, unchanged. \footnote{The probability $e^{-\tau(x)}$ is exact at the photon's frequency, so a chain of structures that are each thin at that frequency still interacts at the correct rate. Structures with $\tau_0<1$ are never replaced by a draw; the driver follows them with exact transport.}
\item Otherwise, select the nearest table node based on the photon's entry frequency and angle and the structure's optical depth, rescaled for its temperature (\S\ref{sec:cube}). For cubes, the entry-position bin on the face is an additional node coordinate. Draw one complete row at random from that node.
\item Add the row's scattering count to the structure and deposit in it the photon's momentum change, $(h\nu/c)(\hat{\mathbf n}_{\rm in}-\hat{\mathbf n}_{\rm out})$. Place the photon on the exit face specified by the sampled row. Calculate its exit position by adding the stored displacement $\delta\ell$ to the entry position, clipped to the face boundaries if necessary. Assign the stored exit frequency and direction, transformed back to the lab frame, and advance its clock by $\delta t$.
\item If the structure is not cold and optically thick, follow the photon with exact Monte Carlo transport, scattering by scattering, until it exits the structure. On a grid, optically thin cells are instead crossed with delta tracking (\S\ref{sec:cube}).
\item Repeat from step (i) until the photon leaves the domain; record its final frequency, direction and escape time.
\end{enumerate}

We use two versions of the driver. In the mean-field version, individual clump positions are not tracked. The distance to the next clump is drawn from a flight length distribution,\footnote{For independently placed clumps, the flight length $\ell$ follows $P(\ell)=\lambda^{-1}e^{-\ell/\lambda}$, where $\lambda$ is the mean distance between clumps. This overestimates the flights for non-overlapping clumps, so for those fields we use distributions measured from synthetic fields. The flight is on average $20\%$ shorter than the mean spacing, because clumps that cannot overlap take up part of every sightline, leaving less empty space between them. Only the dimensionless distribution is stored, and the length scale is set by the covering factor.} the impact parameter from $P(b)=2b$, and the clump velocity from the imposed velocity field. For a coherent outflow, we use the velocity at the point where the photon enters the clump. For random clump velocities, we use the stored velocity of the nearest clump in the reference field, so that repeated encounters with the same clump retain the same velocity. In the geometry-matched version, every clump is placed explicitly. Although slower, it makes no mean-field approximation for the free-flight distances or impact parameters.

When compared with \textsc{colt} fields of spheres, which \textsc{colt} represents on a Cartesian grid, the mean-field driver needs an encounter rate about 1.2--1.3 times higher. The staircase surfaces add crossings that smooth spheres do not have: about a quarter of \textsc{colt}'s crossings are immediate re-entries into the sphere just left (Appendix~\ref{app:grid}).

\subsection{Moving clumps}
\label{sec:moving}
We include bulk motion by transforming the photon frequency into the rest frame of each clump. For a clump moving with velocity $\vek V$, we define $\vek u=\vek V/v_{\rm th}$, where $v_{\rm th}$ is the thermal velocity of the clump. We then draw the exit state from the static kernel and transform the exit frequency back to the lab frame. Thus, the same kernel table can be used for both static and moving clumps, without adding velocity as a table dimension. Only the clumps' own velocities enter: each clump moves as a whole, and between clumps the photon flies freely, so the velocity of the gas between them plays no role. The kernel neglects velocity gradients within the clump. This approximation is accurate when the velocity change across the clump is small compared with its thermal velocity. In the outflow of \S\ref{sec:movingresults} at $v_{\max}=50~{\rm km\,s^{-1}}$, this change is $0.25\,v_{\rm th}$, and removing the velocity gradient inside the clumps from the \textsc{colt} calculation changes the mean shift by about $1\%$, within the run-to-run noise.

\subsection{The cube kernel for gridded simulations}
\label{sec:cube}
For hydrodynamic simulations, the kernel operates on one grid cell rather than one clump. Each cell is uniform in density, temperature, and velocity, has six faces, and represents the scale on which the cold gas is resolved (\S\ref{sec:sims}). 
The cube is illuminated through one face, and the photon can leave back through the entry face, through one of the four side faces, or through the far face.
The grid is listed in Table~\ref{tab:kernels}. Box~1 uses the first six optical-depth nodes, while Box~2 and the halo use all eight; the small number of cells with $\tau_0>10^6$ are assigned to the highest node. At each node, $3\times10^4$ photons are injected uniformly over the entry face. Photons that cross without scattering are not stored. Instead, at each encounter the driver computes the probability of crossing without scattering, $e^{-\tau(x)}$, from the optical depth at the photon's frequency along its straight path, and with that probability passes the photon through unchanged. Otherwise, it draws one of the stored states, all of which scattered at least once. The number of stored states increases with optical depth, from a median of $3.3\times10^3$ at $10^4$ to $2.9\times10^4$ at $10^6$. This sets the sampling floor of each node.
The exit position also depends on where the photon enters, so we divide each entry face into $6\times6$ bins. Kernel draws use the stored crossings from the photon's entry bin. If that bin holds fewer than 30 crossings, the draw uses all crossings at that node instead.

For each simulation cell, the line-center optical depth is $\tau_0=\sigma_0(T)\,n_{\rm HI}\,\Delta x$, where $\Delta x$ is the cell size. We apply the cube kernel to cells that are both optically thick ($\tau_0\geq1$) and cold ($T<T_{\rm cut}$). The selection uses the line-center depth, a fixed property of each cell. The photon's frequency enters through the crossing probability $e^{-\tau(x)}$ (\S\ref{sec:driver}). The temperature cutoff $T_{\rm cut}$ is the temperature where the median cell optical depth crosses unity, and chosen separately for each simulation. Outside this regime, individual scatterings are followed with exact Monte Carlo radiative transfer, using delta tracking in optically thin cells.

We constructed the cube kernel at a single reference temperature, $T_{\rm ref}=10^4$~K. To apply it to a cell at temperature $T$, we sample the table at an effective optical depth $\tau_{\rm tab}=s\tau_0$, where $s=(T_{\rm ref}/T)^{1/2}$. The Doppler width is still calculated from each cell's actual temperature, rather than the reference temperature of the kernel table. Since the Voigt damping parameter $a_{\rm v}\propto T^{-1/2}$, this choice preserves $a_{\rm v}\tau_0$, which controls the wing opacity. This matches the line wings, which set the escape frequencies, but not the line core, where most scatterings happen and whose optical depth is $\tau_0$. Reading the table at $s\tau_0$ therefore gives warm cells ($s<1$) too few scatterings on average and cold cells too many (Appendix~\ref{app:accuracy}; \S\ref{subsec:limit}). If desired, this inaccuracy could be avoided by including temperature as an additional dimension in the kernel table.

Each kernel draw specifies the face through which the photon exits, along with its exit position, frequency, and direction. The exit position is stored relative to the entry point of the training photon, allowing the same displacement to be applied to photons entering at different positions within a given entry-position bin. Occasionally, this places the photon outside the cell; we then move it to the nearest point on the specified exit face. This correction is required for about $14\%$ of kernel draws and introduces an approximation in the spatial transport (\S\ref{subsec:limit}). 

Photons also cross many optically thin cells that the kernel does not treat. Each is thin, but a photon can cross many of them, so their combined optical depth need not be small. We follow them with delta tracking \citep{Woodcock1965,Novak2018}, alongside the kernel draws in the thick cells. We call a cell thin if it is not cold and its line-center optical depth is below a threshold $\tau_{\max}$, a free parameter of the method. In a region of thin cells, we propose collisions at a constant rate $k_{\max}=\tau_{\max}/\Delta x$, which exceeds the line opacity of every cell in the region at any frequency, since $H(a_{\rm v},x)\leq H(a_{\rm v},0)$. 
At each proposed collision, the photon scatters with a probability $k(x)/k_{\max}$, where $k(x)$ is the opacity of its current cell at its frequency in that cell's frame. Otherwise, it continues unchanged. 
The accepted collisions therefore follow exactly the distribution of real scatterings, so the combined optical depth of the thin cells is retained, and $\tau_{\max}$ affects only the speed. 
To keep each step inside the region, we precompute for every thin cell a lower bound on its distance to the nearest cell that is not thin. 
A photon advances at most this distance before re-reading the bound at its new position, and returns to cell-by-cell transport where the bound falls below one cell width. 
Delta tracking does not record the path length through individual thin cells. Our results use path lengths only in cold gas.

Constructing the eight-node cube table requires about 9 core-hours with an optimized build of \textsc{colt}, most of which are spent at the highest optical depth, $\tau_0=10^6$. This is a one-time cost, since the same table is reused throughout the calculation, and is excluded from the speedups reported below.

\section{Results}
\label{sec:results}

We now test whether the kernel method can accelerate Ly$\alpha$ transfer while accurately preserving statistics of both the escaping radiation and its interactions with the gas. We first examine the information lost through core skipping (\S3.1). We then test the kernel on individual clumps and ask whether successive draws reproduce transport through more complex geometries (\S3.2). Next, we apply the method to turbulent multiphase boxes and a cosmological halo (\S3.3). Finally, we assess accuracy and computational speedup (\S3.4). Throughout, we compare against exact Monte Carlo transport with \textsc{colt} \citep{Smith2015}.

\subsection{Information lost in core skipping}
\label{sec:whydraw}

Core skipping accelerates \lya\ transfer by bypassing repeated near-line-center scatterings \citep{AveryHouse1968,Ahn2002,Smith2015}. It often preserves the emergent spectrum, but the skipped scatterings contribute to the time photons spend in the gas, the radiation force, and the scattering rate. They can also affect whether photons are reflected or transmitted by an optically thick region. We examine these effects using exact \textsc{colt} transport as a reference.

We also test a separate \emph{core-visit kernel}, introduced
in \S\ref{sec:kernel}. It replaces each sequence of core
scatterings with a draw from exact Monte Carlo outcomes.
Wing scatterings are still followed individually.
Unlike the clump-crossing kernels used in subsequent sections, this kernel replaces only the core scatterings, which core skipping removes, and it runs inside \textsc{colt}. The two methods can therefore be compared directly, including the radiation field inside the gas. A clump-crossing kernel would treat the whole slab or sphere as a single clump and return only the photon's exit state.
As we show below, the core-visit kernel recovers both the escape-time
distributions and the internal radiation field that
core skipping fails to reproduce.

\medskip
\noindent\textbf{Escape times and transmission.}
Consider a slab with $\tau_0=10^5$, illuminated isotropically from outside at line center. Exact transport produces two very different escape channels. Nearly all photons are reflected, escaping after a mean time of $0.025\,t_{\rm light}$, where $t_{\rm light}$ is the light crossing time. The small fraction that cross the slab spend much longer inside, with a mean escape time of $15.05\,t_{\rm light}$.

Fixed core skipping with $x_{\rm crit}=3$ overestimates the transmitted fraction by a factor of 50 (Table~\ref{tab:delay}). Could we correct the missing trapping time by adding a delay to each skipped core episode? We test
\begin{equation}
t_{\rm esc}\rightarrow t_{\rm esc}+n_{\rm core}\Delta t,
\end{equation}
where $n_{\rm core}$ is the number of skipped episodes. We calibrate $\Delta t$ to match the mean total escape time of exact transport, rather than the time actually spent in the core. This allows the correction to compensate for errors in the photon trajectory as well as the skipped scatterings.

\begin{figure}
    \centering
    \includegraphics[width=\columnwidth]{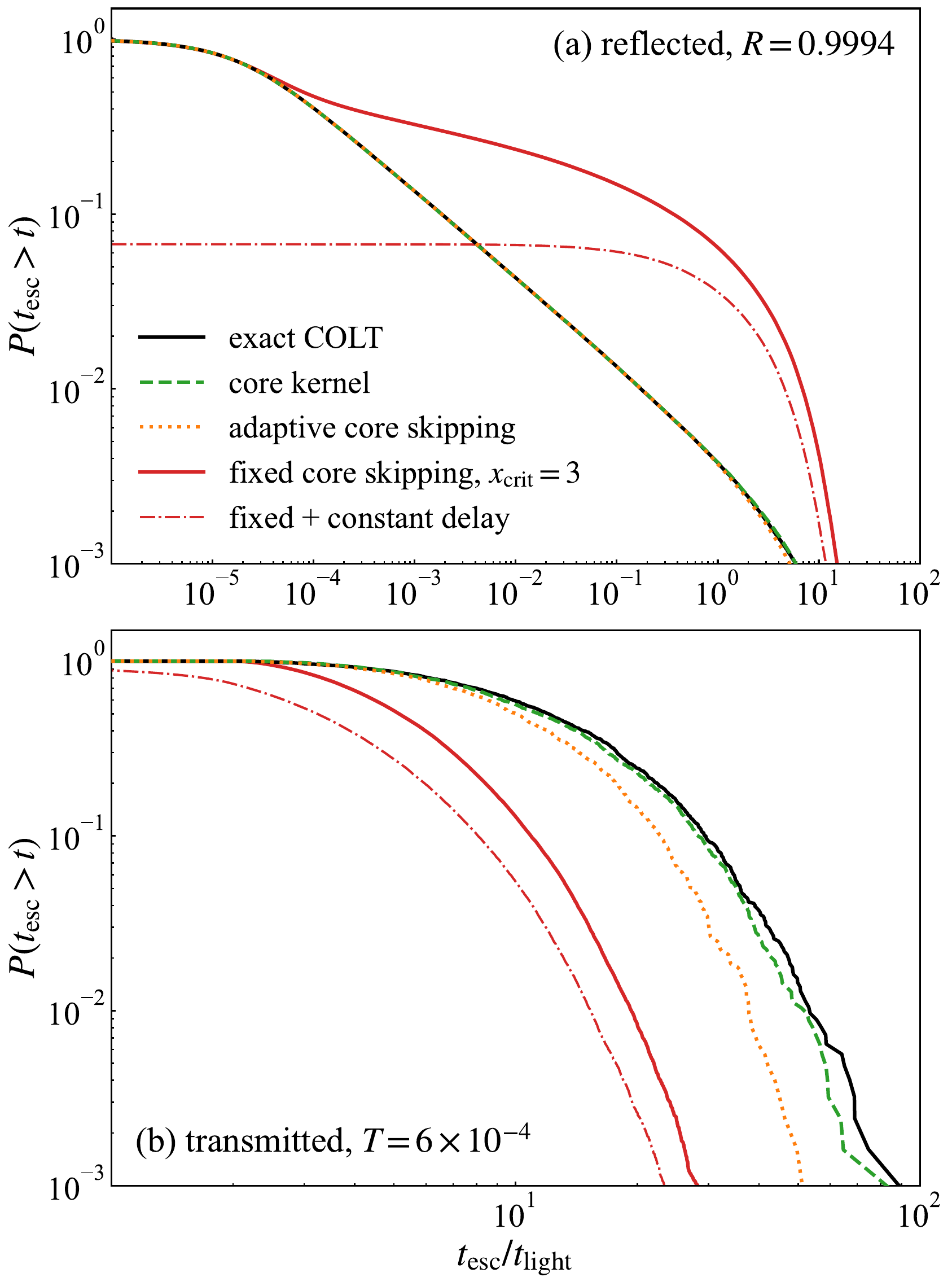}
    \caption{Escape time survival by exit face for a slab at $\tau_0 = 10^{5}$ under external illumination. The core-visit kernel follows exact transport in both channels. Fixed core skipping, either with or without a constant delay, does not. Adaptive skipping is close but escapes the transmitted channel too early.}
    \label{fig:delay}
\end{figure}

This correction fails for two reasons. First, it cannot change whether a photon is reflected or transmitted. Second, fixed core skipping already makes reflected photons spend too long in the slab (Fig.~\ref{fig:delay}). Matching the overall mean therefore requires a negative $\Delta t$, giving most reflected photons negative escape times. A physical delay, such as the mean free time multiplied by the number of skipped scatterings, would be positive and would lengthen the escape times further.

Adaptive core skipping \citep{Smith2015} instead sets $x_{\rm crit}=\frac{1}{5}(a\tau_0)^{1/3}$, with no skipping when $a\tau_0\leq1$. Here $\tau_0$ is the line-center optical depth from the photon to the edge of the surrounding uniform gas. \textsc{colt} computes it in two parts and adds them: the depth from the photon to the nearest wall of its cell, and the smallest depth from that cell outward to where the gas changes, taken over a few directions. In our slab and sphere, this is the depth to the nearest surface to within one cell. Adaptive core skipping recovers the correct reflected and transmitted fractions, but transmitted photons still escape too early. The core-visit kernel reproduces both the escape fractions and the separate escape-time distributions (Table~\ref{tab:delay}; Fig.~\ref{fig:delay}). Recovering the mean escape time alone is therefore not enough: the two escape channels must be treated correctly.

\medskip
\noindent\textbf{Radiation force and energy density.} We next consider the radiation force in a uniform sphere with a central source. We measure the force multiplier $M_{\rm F}$, the total radiative force in units of $L/c$, using the gradient of the radiation energy density $u$ \citep{Lorinc2025}:
\begin{equation}
M_{\rm F}=-\frac{c}{3L}\int \frac{{\rm d}u}{{\rm d}r}
4\pi r^2\,{\rm d}r.
\end{equation}
We use this estimator for all methods because a core-visit draw returns only the photon's state at the end of the visit. The energy density needs only the path length $c\,\delta t$, while the force estimator in \textsc{colt} needs the direction and frequency of every path segment inside the visit, which the draw does not keep.

\begin{figure}
	\centering
	\includegraphics[width=\columnwidth]{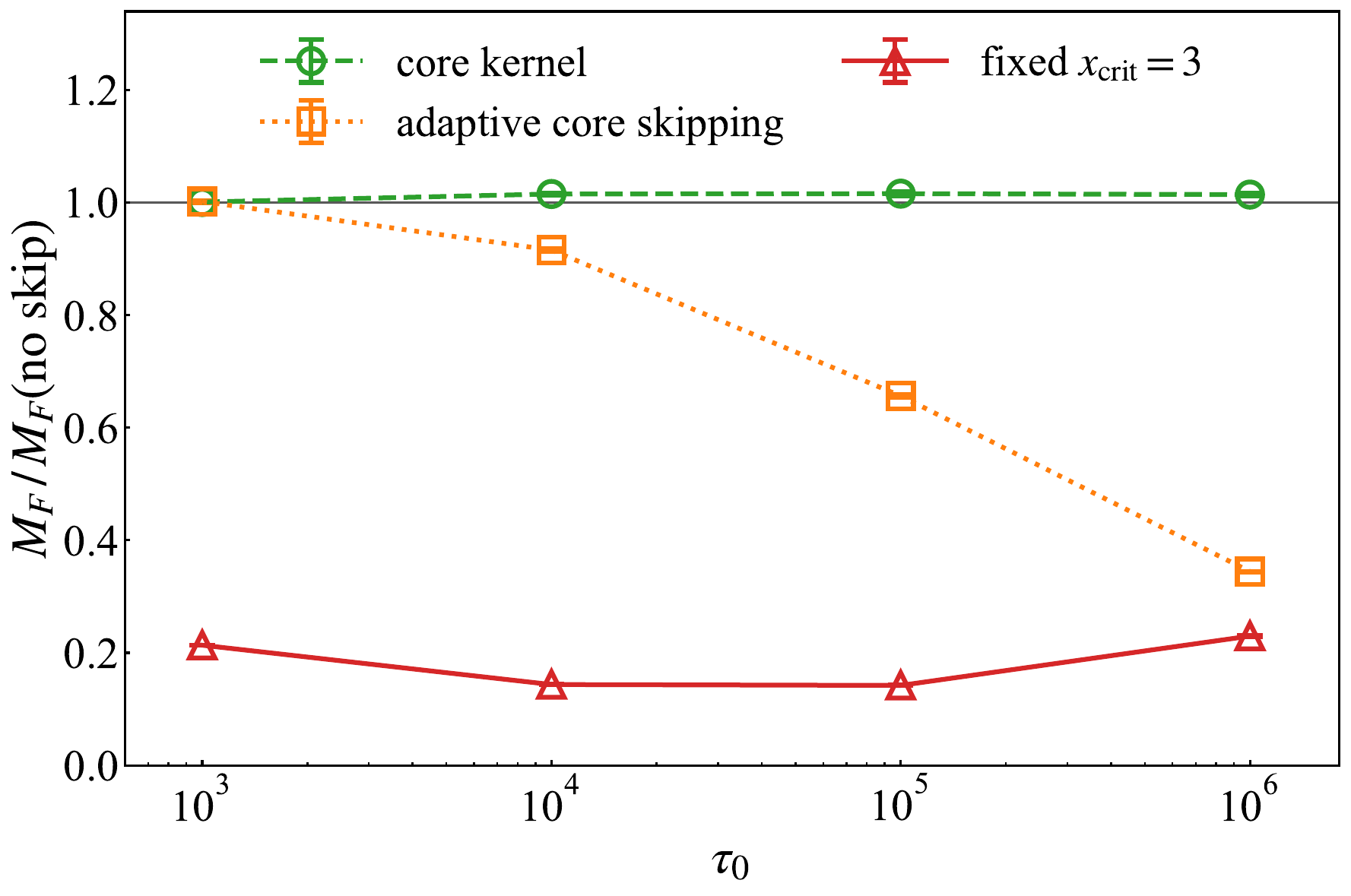}
	\caption{Force multiplier $M_F$ for a uniform sphere with a central source, normalized to exact \textsc{colt} transport, against optical depth. The core-visit kernel recovers the exact force, while core skipping underestimates it at high optical depth. Adaptive core skipping is inactive at $\tau_0=10^3$ ($a\tau_0=0.47<1$), where it reduces to exact transport. Error bars show run-to-run scatter.}
	\label{fig:mf}
\end{figure}

At $\tau_0=10^6$, fixed and adaptive core skipping recover only 23\% and 34\% of the force multiplier measured by exact transport (Fig.~\ref{fig:mf}). Adaptive skipping performs increasingly poorly at higher optical depth, as more core scatterings are omitted. The core-visit kernel, in contrast, reproduces the exact-transport estimate over the tested range.

\begin{figure}
\centering
\includegraphics[width=\columnwidth]{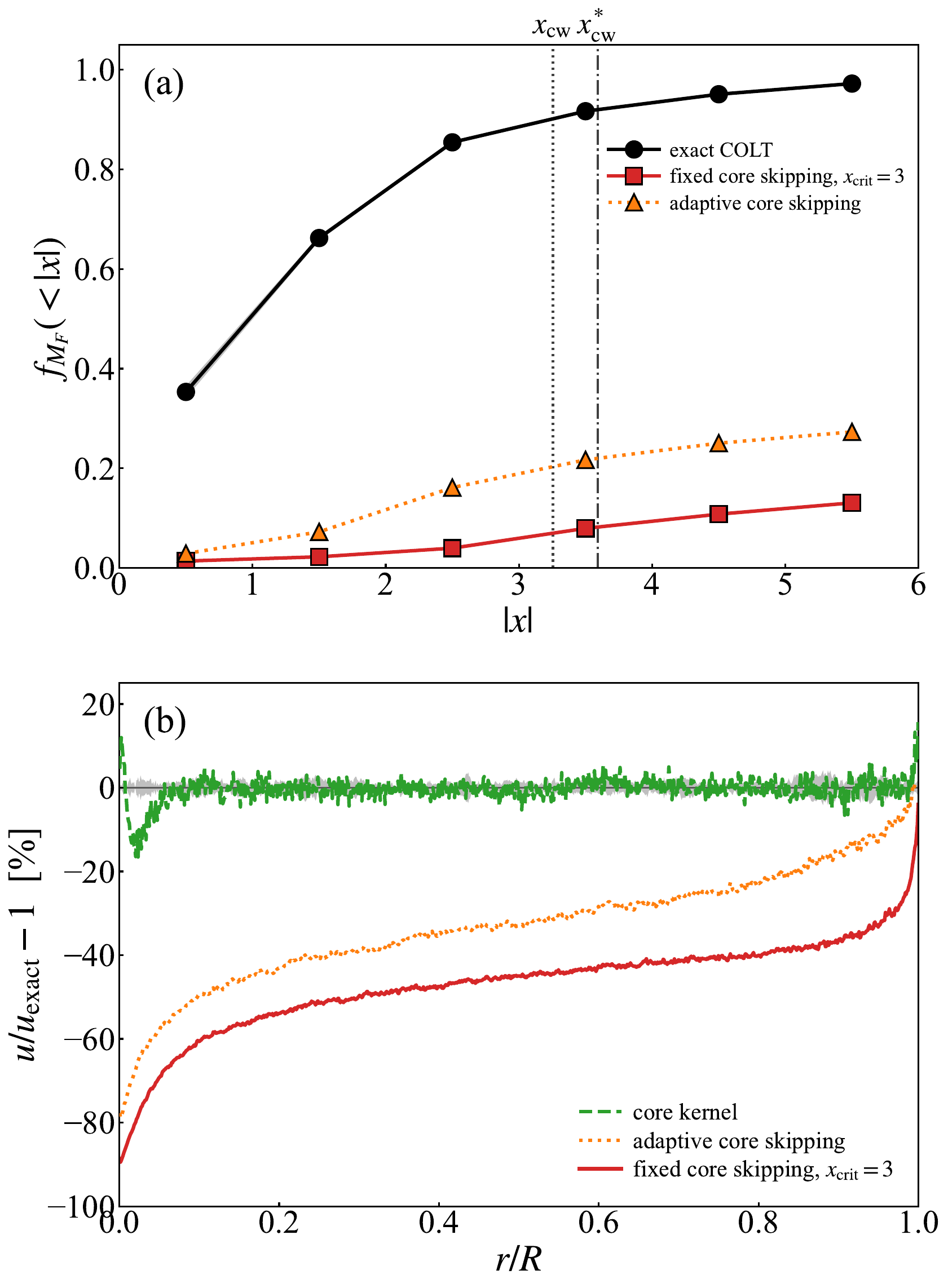}
\caption{Interior radiation field of a $\tau_0=10^{6}$ sphere with a central source. (a) Cumulative fraction of the force multiplier contributed by photons with frequency below $|x|$ along the direct momentum route. (b) Fractional difference of the energy density from exact \textsc{colt}, $u/u_{\rm exact}-1$. The core-visit kernel agrees to within 2\% over most of the radius, while both core-skipping schemes underestimate the energy density by 30--90\%.}
\label{fig:interior}
\end{figure}

The reason is clear from Fig.~\ref{fig:interior}(a): much of the radiation force comes from photons at frequencies where core skipping operates. Figure~\ref{fig:interior}(b) shows the resulting errors in the radial energy density. Both core-skipping schemes underestimate it by 30--90\%, while the core-visit kernel agrees with exact transport to within 2\% over most of the sphere.

\medskip
\noindent\textbf{Scattering counts.}
Core skipping also discards scatterings that contribute to
radiative excitation. As we show in \S\ref{sec:sims} (Fig. \ref{fig:nscat_box2}), fixed core
skipping severely underestimates the scattering count,
while adaptive skipping suppresses the high-count tail
of its distribution. This matters for applications such
as Ly$\alpha$ pumping, which depend on the scattering
rate within the gas. Our core-visit tables do not store the number of scatterings in each visit, although they could; the sphere and cube tables do (\S\ref{sec:kernel}). Our core-visit tables do not store the number of scatterings in each visit because the tests here do not need it, although it could be added. 

These tests show that core skipping can lose important
information about photon transport, even when it
reproduces the emergent spectrum. The core-visit kernel
recovers the escape-time distributions and internal
radiation field in our slab and sphere tests.
We now extend this approach to entire clump crossings.

\begin{table}
\centering
\caption{Reflection and transmission through a slab with $\tautot=10^{5}$ under isotropic external illumination. For each channel, the escape-time distribution is compared with no-skip \textsc{colt} using the KS distance. Fixed core skipping overpredicts transmission by a factor of 50, and a constant delay does not recover the correct split. Adaptive core skipping recovers the split but releases transmitted photons too early, whereas the core-visit kernel reproduces both channels.}
\label{tab:delay}
\begin{tabular}{lcccc}
\hline
Run & $R$ & $T$ & $\mathrm{KS}_{\rm refl}$ & $\mathrm{KS}_{\rm trans}$ \\
\hline
no core-skip & $0.9994$ & $0.00062$ & --- & --- \\
fixed $x_{\rm crit} = 3$ & $0.969$ & $0.031$ & $0.202$ & $0.477$ \\
fixed $+$ delay & $0.969$ & $0.031$ & $0.933$ & $0.618$ \\
adaptive & $0.9994$ & $0.00062$ & $0.001$ & $0.119$ \\
core-visit kernel$^{\dagger}$ & $0.9994$ & $0.00062$ & $0.001$ & $0.039$ \\
\hline
\end{tabular}
\par\smallskip
{\footnotesize $^{\dagger}$Exact transport is enforced within $\tau_{\rm min}=4000$ of a face.}
\end{table}


\subsection{Tests of the Clump Kernel}
\label{sec:controlled}

We next test the clump kernel against exact transport in several idealized setups, including problems commonly studied in Ly$\alpha$ radiative transfer. We begin with individual clump crossings, then consider fields of multiple clumps, moving clumps, and escape through an aperture. These tests establish whether kernel draws can be chained accurately through increasingly complex geometries.

\subsubsection{Single clumps}
\label{sec:single}

The first requirement is that a single kernel draw reproduce the response of a clump. We compare slabs and spheres against independent \textsc{colt} calculations that were not used to construct the tables.

\begin{figure}
\centering
\includegraphics[width=\columnwidth]{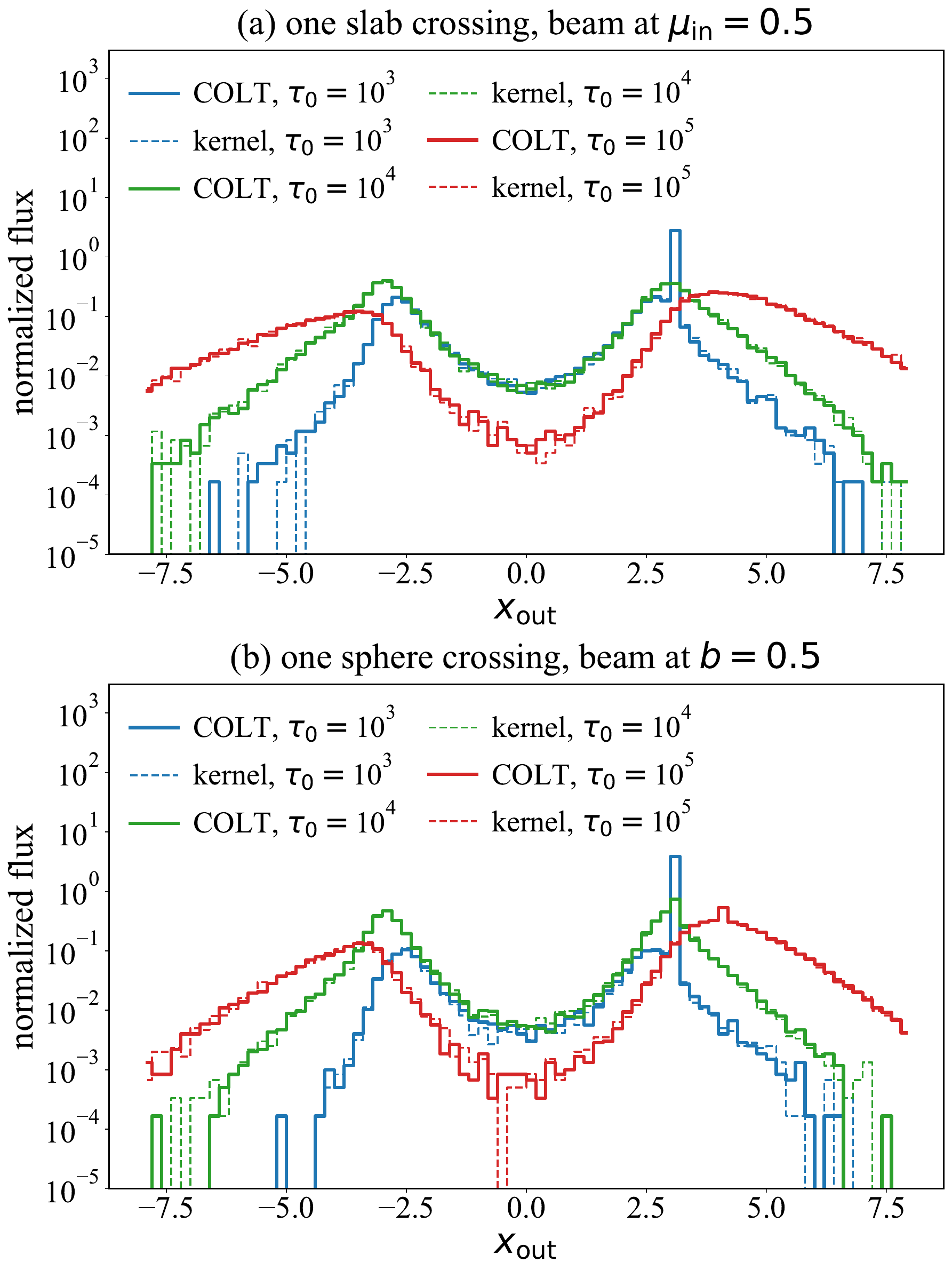}
\caption{Single clump tests against independent \textsc{colt} runs. Panels (a) and (b) show the emergent frequency $x_{\rm out}$ for a slab with $\mu_{\rm in}=0.5$ and a sphere with $b=0.5$, both entered near the core--wing transition, at $x_{\rm in}=3$ for $\tau_0=10^{3}$ and $10^{4}$ and at $x_{\rm in}=4$ for $\tau_0=10^{5}$. Dashed curves show kernel draws.}
\label{fig:single}
\end{figure}

Figure~\ref{fig:single} shows the exit-frequency distributions for photons entering near the core--wing transition, where the response is most sensitive to the incident frequency. The kernel reproduces the spectra over $\tau_0=10^3$--$10^5$. At $\tau_0=10^5$, we also test six incident states spanning line center and the core--wing transition, with normal and grazing incidence. The reflected and transmitted fractions agree closely with exact transport, as do the distributions of exit frequency, direction, and residence time. All these entry states lie on table nodes, so this is the kernel's best case. Between nodes, the nearest-node lookup is less accurate for a single crossing, which we study in Appendix~\ref{app:accuracy}. The clump fields and simulations below, where most entries fall between nodes, test the lookup in use.

\subsubsection{A clumpy slab: the mirror-to-window transition}
\label{sec:m2w}

Agreement for a single crossing does not guarantee accuracy after many encounters. A more demanding test is the mirror-to-window transition of \citet{Gronke2016}. We place spherical \ion{H}{i} clumps in a slab and vary their covering factor $\fc$ at fixed total column density. At low $\fc$, photons mainly reflect from clump surfaces. At high $\fc$, repeated encounters shift them into the wings, allowing them to pass through individual clumps. The spectrum then approaches that of a homogeneous medium.

For a static slab, the predicted critical covering factor is
\begin{equation}
f_{\rm c,crit} =
\begin{cases}
\left(a_{\rm v}\tau_0/\sqrt{\pi}\right)^{1/3},
    & a_{\rm v}\tau_0 > 17, \\
2.1, & a_{\rm v}\tau_0 \leq 17,
\end{cases}
\end{equation}
where $\tau_0$ is the total line-center optical depth from the slab mid-plane to its boundary.

\begin{figure}
\centering
\includegraphics[width=\columnwidth]{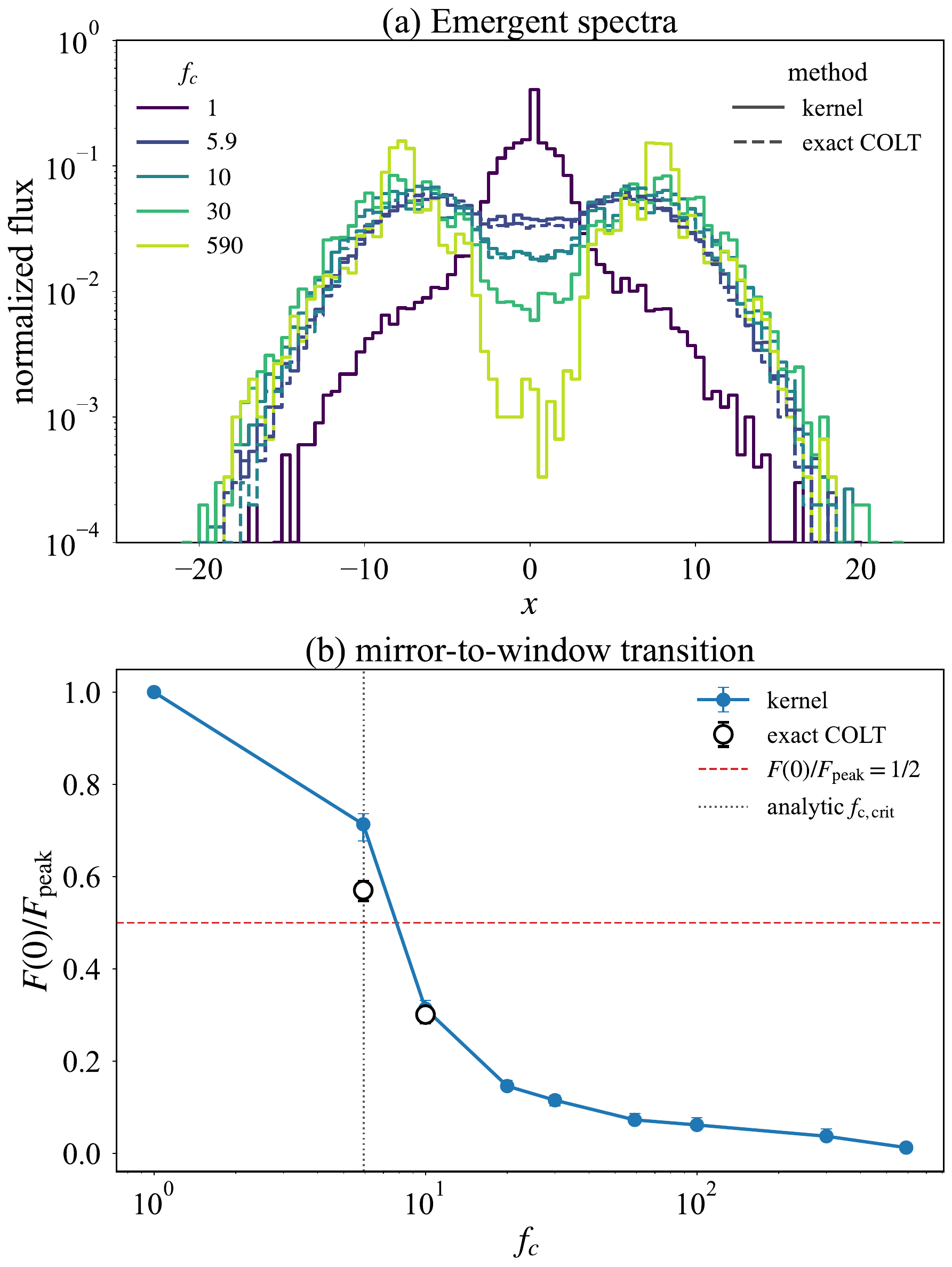}
\caption{Mirror-to-window transition at fixed $N_{\rm H\,I}=1.33\times10^{19}\,{\rm cm^{-2}}$. (a) Emergent spectra for different covering factors, comparing the kernel (solid) with exact \textsc{colt} (dashed). (b) $F(0)/F_{\rm peak}$ versus $f_{\rm c}$ for the kernel (filled circles) and exact \textsc{colt} (open circles), with bootstrap 16--84\% intervals. The transition occurs at $f_{\rm c}=7.8$ for the kernel and $\simeq6.8$ for exact transport (interpolated), compared with the analytical prediction of $5.9$ (vertical dotted line). The horizontal dashed line marks $F(0)/F_{\rm peak}=1/2$.}
\label{fig:m2w}
\end{figure}

Figure~\ref{fig:m2w}(a) shows the evolution from a central peak to a double-peaked spectrum as $\fc$ increases. We compare the kernel with exact \textsc{colt} calculations at $\fc=5.9$ and 10, in which \textsc{colt} represents the spheres on a Cartesian grid (Appendix~\ref{app:grid}).
The spectra agree well, although the kernel retains a stronger central peak at $\fc=10$. Using $F(0)/F_{\rm peak}=1/2$ to define the transition, we obtain $\fc=7.8$ for the kernel and $\fc\simeq6.8$ for exact transport, compared with the analytical prediction of 5.9 (Fig.~\ref{fig:m2w}b). The kernel thus captures the transition from surface reflection (`mirror') to transmission (`window') through clumps.

\subsubsection{Transport through 3D clump fields}
\label{sec:randsphere}

We next test whether kernel draws can be chained through a three-dimensional field of clumps. A clean test needs the kernel and the exact calculation to see the same clump geometry. We therefore build the clumps from single grid cells, which \textsc{colt} and the cube kernel represent in the same way.

The field is a slab of $36\times36\times48$ cells, with randomly chosen cold clumps, each with line-center optical depth $\tau_0=10^5$ across the cell at $T=10^4$~K. The other cells are empty. A source in the mid-plane emits photons at line center, isotropically and uniformly across the plane. Photons reflect off the sides of the slab and escape through its top and bottom faces. Neighboring cold cells join into larger structures, so photons meet both isolated cubes and extended, irregular clumps. The kernel calculation uses the cube table and the same grid driver as the simulations in \S\ref{sec:sims}.

\begin{figure}
\centering
\includegraphics[width=\columnwidth]{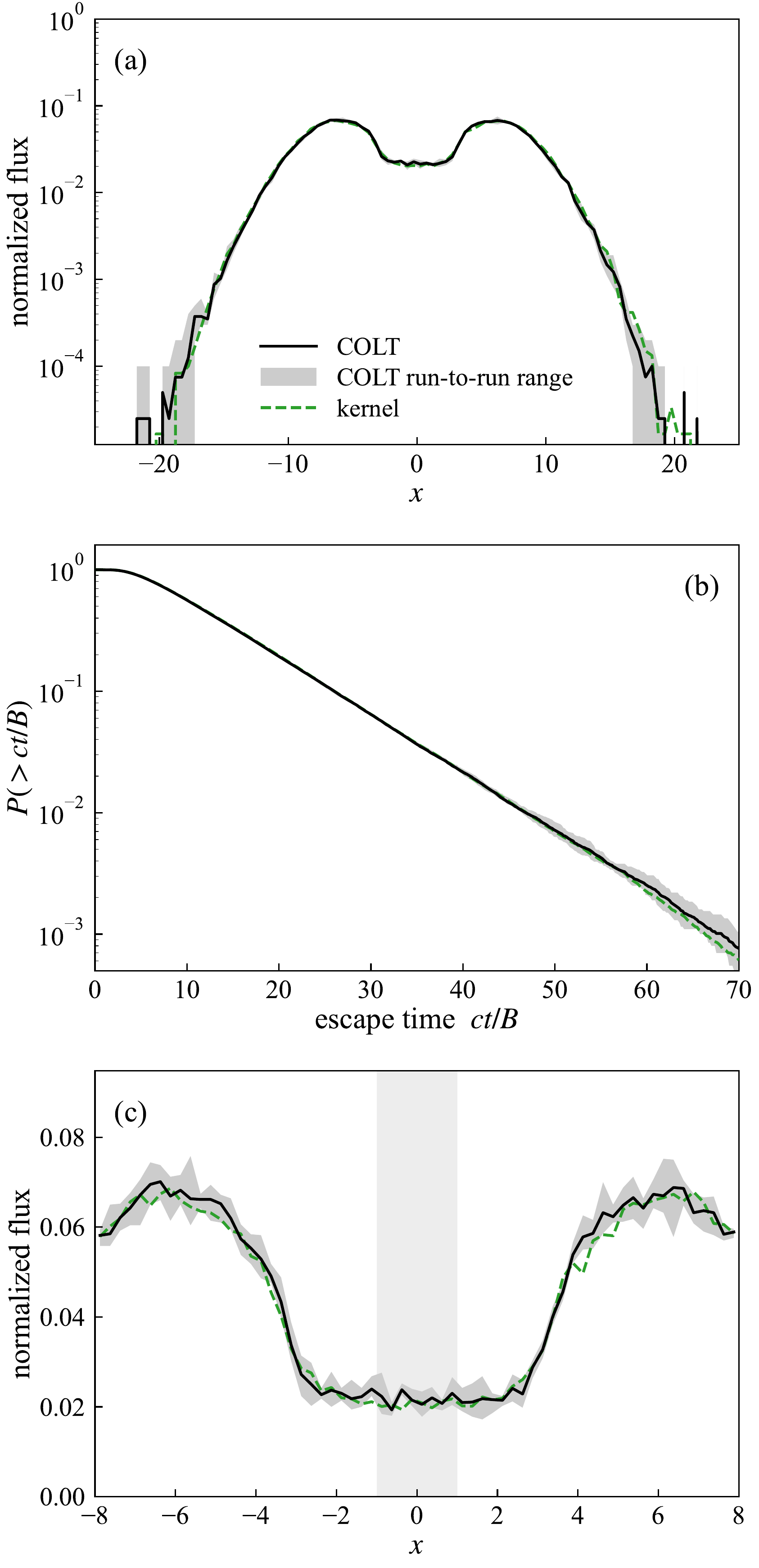}
\caption{Chained kernel draws compared with exact \textsc{colt} in a field of cubic clumps. (a) Emergent spectrum. (b) Escape-time survival function. (c) Line-center flux with $|x|<1$ shaded. Solid lines show the mean of four \textsc{colt} runs, with their range shaded, and dashed lines the kernel.}
\label{fig:cubefield}
\end{figure}

Figure~\ref{fig:cubefield} compares the two calculations. The kernel reproduces the escape-time distribution, while the emergent spectrum is slightly broader. The mean scattering count is close to exact transport. Even after about 90 kernel draws per photon, chained draws reproduce exact transport to within a few percent.

Fields of spherical clumps are a harder comparison. \textsc{colt} represents each sphere on a Cartesian grid, while the kernel treats it as smooth, and this difference alone changes transport near line center.

\subsubsection{Moving clumps}
\label{sec:movingresults}

The kernel tables are constructed for static gas. Can they also describe moving clumps? We test this for coherent outflows and random clump velocities, transforming the photon frequency into each clump's rest frame before sampling its crossing.

\begin{figure}
\centering
\includegraphics[width=\columnwidth]{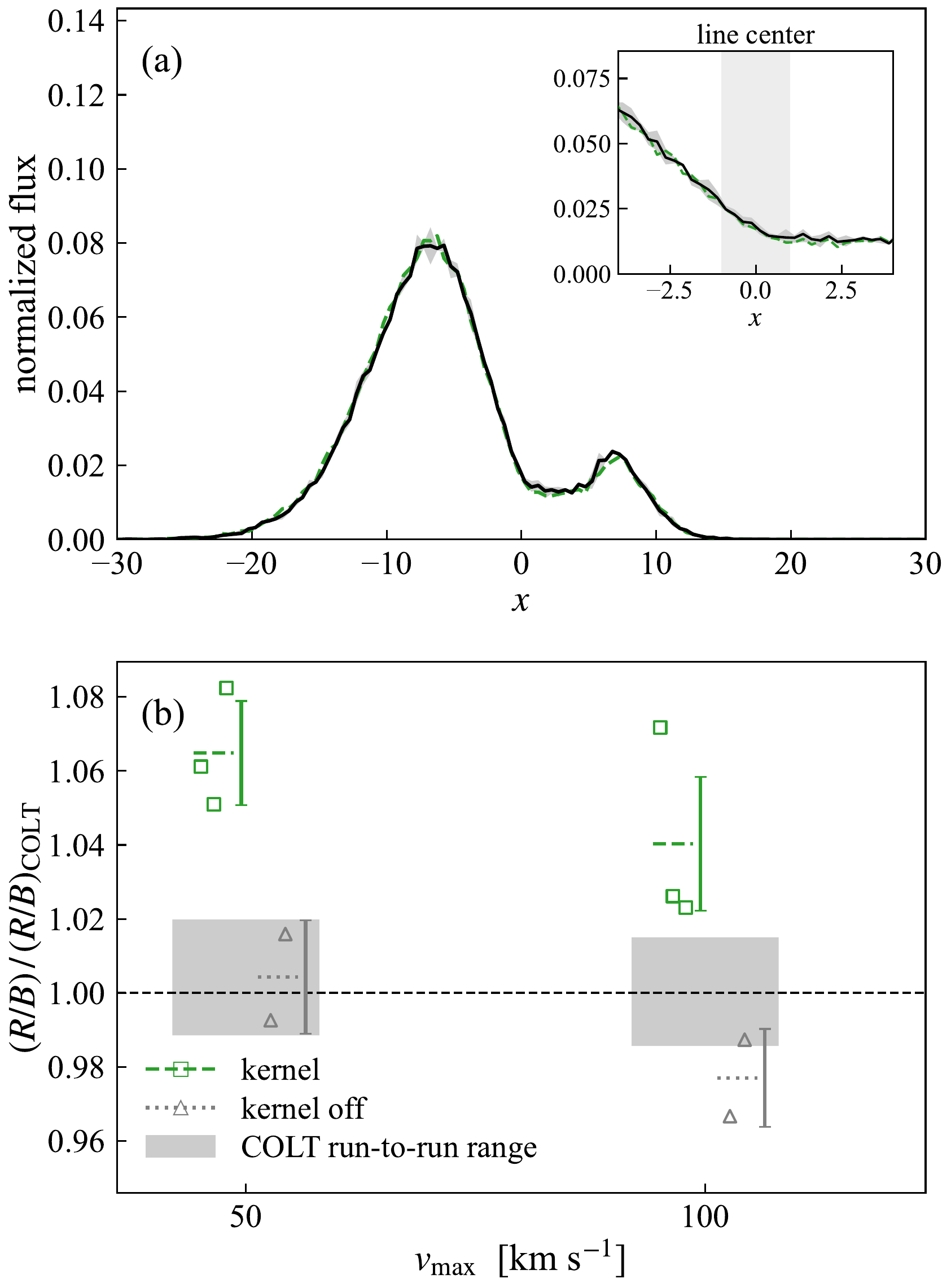}
\caption{Clumpy outflow. (a) Emergent spectra at $v_{\max}=50\kms$ from exact \textsc{colt} (solid black, with the range of three runs shaded) and the kernel (dashed). The inset zooms in on line center, with $|x|<1$ shaded. (b) Red-to-blue photon ratio, $R/B=N(x<0)/N(x>0)$, relative to exact \textsc{colt}, for the kernel (squares) and for the same driver with the kernel switched off (triangles), offset horizontally for clarity. Symbols show individual runs, short lines their means, and error bars $\pm1$ standard error. The bands show the range of the \textsc{colt} runs about their mean, and the dashed line marks equality with \textsc{colt}.}
\label{fig:outflow}
\end{figure}

We first add a coherent outflow to the cube field of \S\ref{sec:randsphere}. Each clump moves away from the mid-plane with a speed that rises linearly with height, from zero at the mid-plane to $v_{\max}$ at the surfaces. The kernel reproduces the shape of the emergent spectrum (Fig.~\ref{fig:outflow}a). Its red-to-blue ratio, which doubles between $v_{\max}=50$ and $100\kms$, is a few percent higher than in \textsc{colt}. With the kernel switched off, the same driver matches \textsc{colt} (Fig.~\ref{fig:outflow}b), so the transformation into each clump's frame is accurate. The small difference comes from the kernel draws, most likely from rounding the entry frequency to the nearest table node (Appendix~\ref{app:accuracy}).

For spherical clumps with random velocities, the kernel also reproduces the symmetric line broadening, with line widths accurate to within 8\% over the tested range. Thus, the same static kernel can capture the main effects of clump motion without introducing velocity as an additional table dimension.

\subsubsection{An aperture geometry}
\label{sec:amg24}

Finally, can the kernel recover the competition between escape through an opening and escape through optically thick gas? We test this using the aperture geometry of \citet{AMG2024}. Photons are emitted isotropically at line center from the mid-plane of an empty cavity. The cavity lies between two neutral-hydrogen sheets, and the upper sheet is punctured by periodically spaced square holes. Photons can escape through either the holes or the sheets. In the kernel calculation, each sheet is a uniform slab. The driver follows each photon's position, so a photon that reaches a sheet escapes if it lands in a hole and otherwise makes one draw from the slab table, which reflects it back into the cavity or transmits it through the sheet. The \textsc{colt} reference resolves the sheets and holes on a Cartesian grid.

\begin{figure}
\centering
\includegraphics[width=\columnwidth]{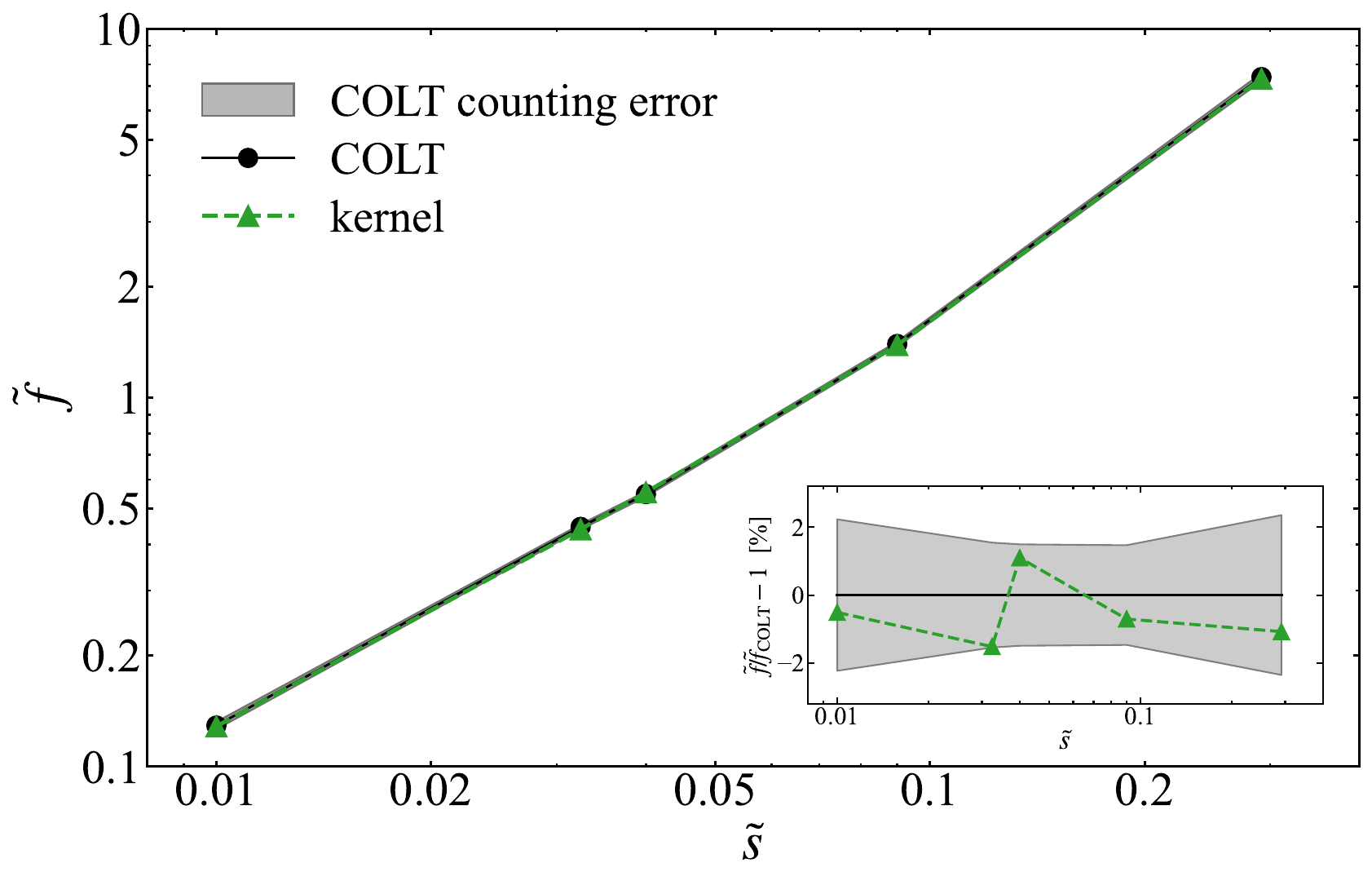}
\caption{Aperture test. Hole-to-slab flux ratio $\tilde{f}$ as a function of fractional hole area $\tilde{s}$ for full \textsc{colt} and the kernel. \textit{Inset:} fractional residual relative to \textsc{colt}. The kernel agrees with \textsc{colt} within the counting error.}
\label{fig:amg}
\end{figure}

We measure the flux ratio
$\tilde f=F_{\rm hole}/F_{\rm slab}$ as a function of the fractional hole area $\tilde s$. Figure~\ref{fig:amg} shows that $\tilde f$ increases linearly with $\tilde s$, as found by \citet{AMG2024}. The kernel agrees with exact \textsc{colt} within photon-counting uncertainties across the tested range. It therefore captures the relative escape probabilities through the two channels.

Together, these tests show that kernel draws can be chained to reproduce transport through complex clump geometries. They capture the mirror-to-window transition, the effects of bulk and random motions, and competing escape routes. Where the kernel and \textsc{colt} use the same cells, as in the cube field, chained draws agree with exact transport to within a few percent. Spheres are harder to compare, because \textsc{colt} represents them on a Cartesian grid while the kernel treats them as smooth, and this difference alone changes transport near line center (Appendix~\ref{app:grid}). We now apply the cube kernel to hydrodynamic simulations.

\subsection{Cell-by-cell transport in hydrodynamic simulations}
\label{sec:sims}

The preceding tests used clumps with prescribed shapes and boundaries. Real multiphase gas is more complex. Cold gas forms sheets, filaments, and connected structures, often without a well-defined clump size. We therefore apply the cube kernel directly to individual cold, optically thick cells of hydrodynamic simulations. As in the cube field of \S\ref{sec:randsphere}, the kernel and exact \textsc{colt} calculations use the same Cartesian grid.

\subsubsection{Turbulent multiphase boxes}
\label{sec:turbulent-boxes}

\begin{figure*}
    \centering
    \includegraphics[width=0.8\textwidth]{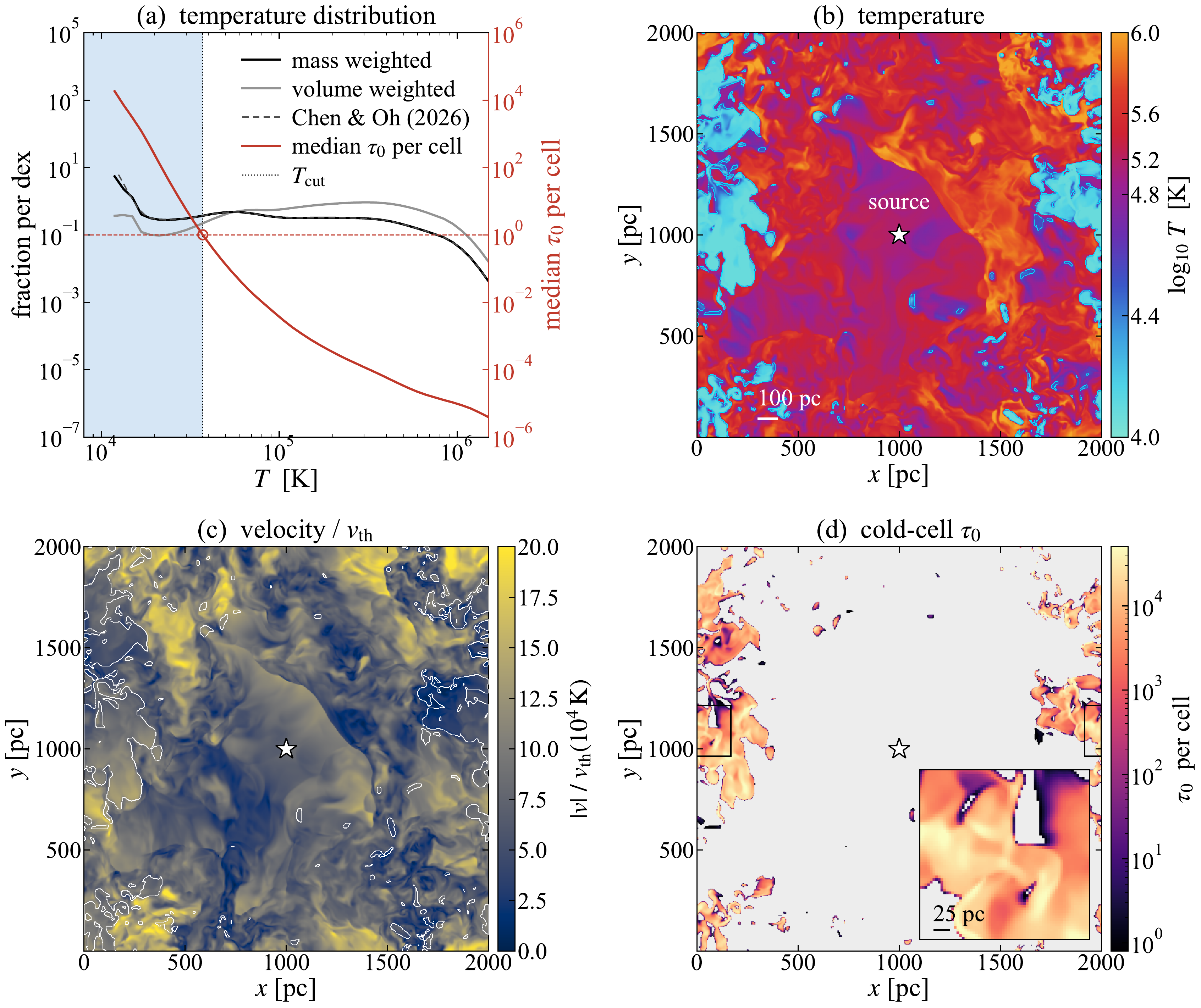}
    \caption{Turbulent Box 2 from \citet{chen2026}
    ($\mathrm{Da}=2$, $\mathcal{M}=0.89$; $512^3$ cells spanning
    2 kpc). (a) Mass- and volume-weighted temperature distributions,
    with the Chen \& Oh reference distribution and median
    line-center optical depth per cell overlaid. The cold-gas threshold,
    $T_{\rm cut}=3.7\times10^4\,{\rm K}$, is defined where the median
    $\tau_0$ crosses unity. (b)--(d) Central source-plane slices
    showing temperature, velocity, and the optical depth of cold
    cells. Cold gas occupies 10.2\% of the volume and contains
    57\% of the gas mass.}
    \label{fig:turb_snapshot}
\end{figure*}

We first test the kernel in two turbulent, radiatively cooling simulations from \citet{chen2026}. The cold gas differs markedly between them. In Box 1, it occupies only 0.6\% of the volume and forms thin sheets. In Box 2, it occupies 10\% of the volume and contains 57\% of the gas mass, mostly in one large connected structure (Fig.~\ref{fig:turb_snapshot}). We place a point source at the center of each box, emitting isotropically at line center, and neglect in-situ \lya\ emission. The kernel replaces crossings of cold, optically thick cells, read from the $10^4$~K table with the temperature rescaling of \S\ref{sec:cube}, while individual scatterings are followed in warmer gas.

Although cold cells are optically thick at line center, photons entering in the wings can cross them without scattering. Most encounters therefore require little work, while a small fraction dominates the computational cost. In Box 2, just 1\% of cold-cell encounters account for 72\% of all scatterings. Replacing these expensive crossings with kernel draws offers substantial savings.

\begin{figure*}
    \centering
    \includegraphics[width=0.8\textwidth]{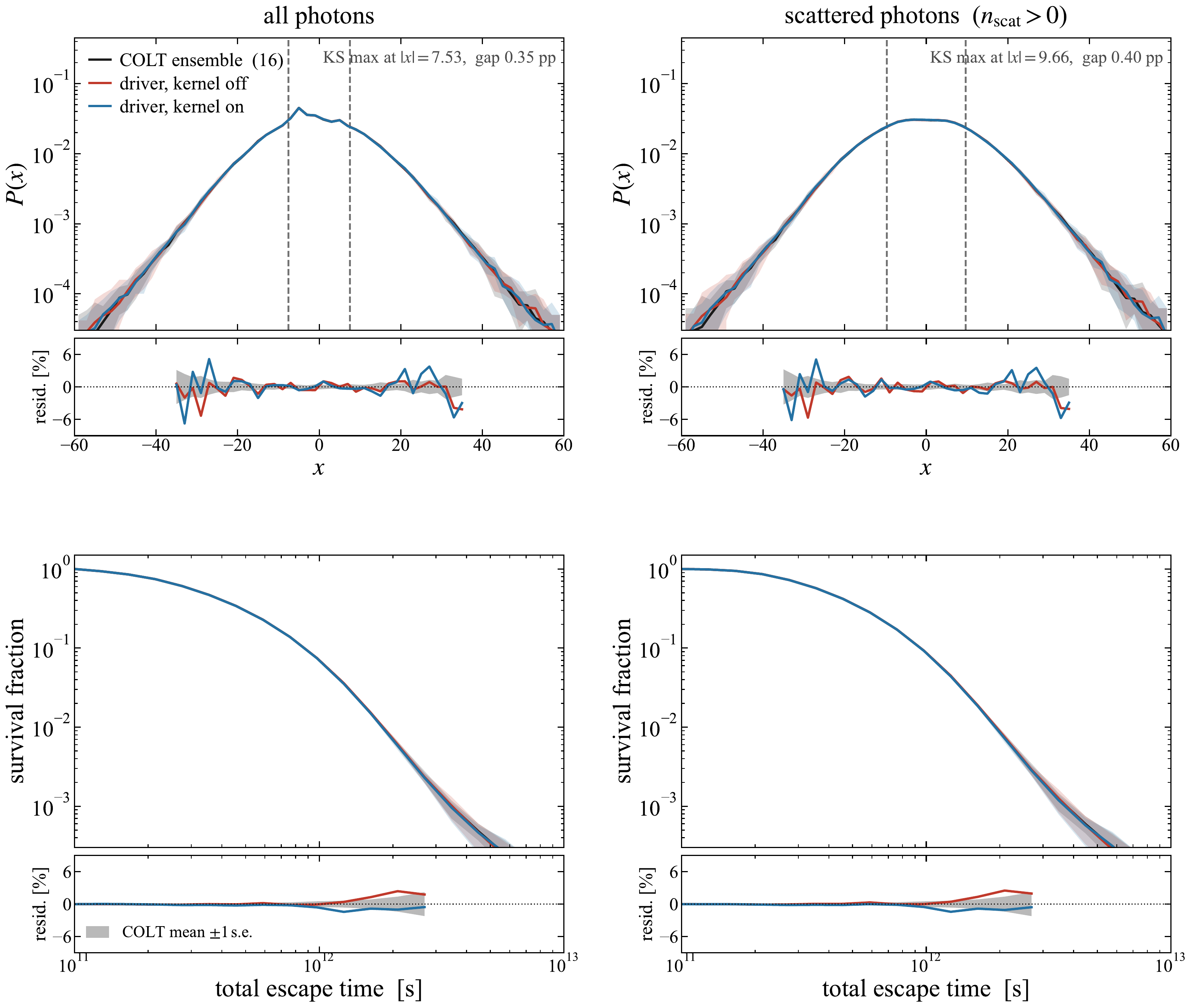}
    \caption{Emergent spectra (top) and escape-time survival functions
    (bottom) in Box 2. Columns show all photons (left) and scattered
    photons only (right). Black curves show sixteen independent
    \textsc{colt} realizations of $6\times10^4$ photons each.
    Red and blue curves show the driver with the kernel disabled
    and enabled, respectively. Residual panels show deviations
    from the \textsc{colt} mean, with grey bands marking $\pm1$
    standard error.}
    \label{fig:turb_spec}
\end{figure*}

The kernel reproduces the emergent spectra and escape-time distributions of exact \textsc{colt} within the run-to-run scatter (Fig.~\ref{fig:turb_spec}). This agreement holds in both boxes, even when we restrict the comparison to photons that scatter.

\begin{figure}
    \centering
    \includegraphics[width=\columnwidth]{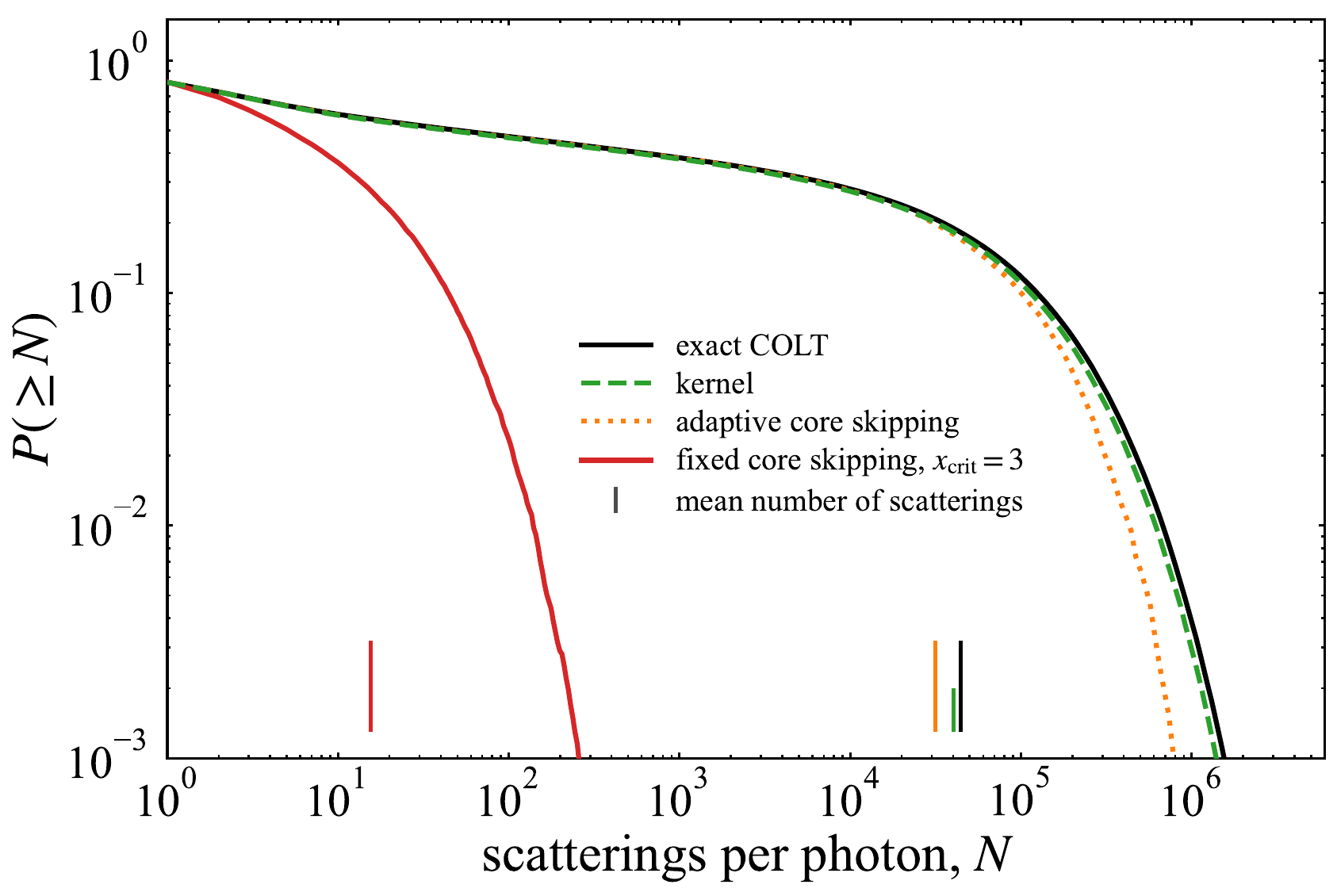}
    \caption{Scattering counts per photon in Box 2. The cube kernel
    reproduces the distribution from exact \textsc{colt}, including
    its high-count tail. Adaptive core skipping suppresses the tail,
    while fixed core skipping strongly underestimates the counts.
    Vertical ticks mark the mean scattering count for each method.}
    \label{fig:nscat_box2}
\end{figure}

\begin{figure}
    \centering
    \includegraphics[width=\columnwidth]{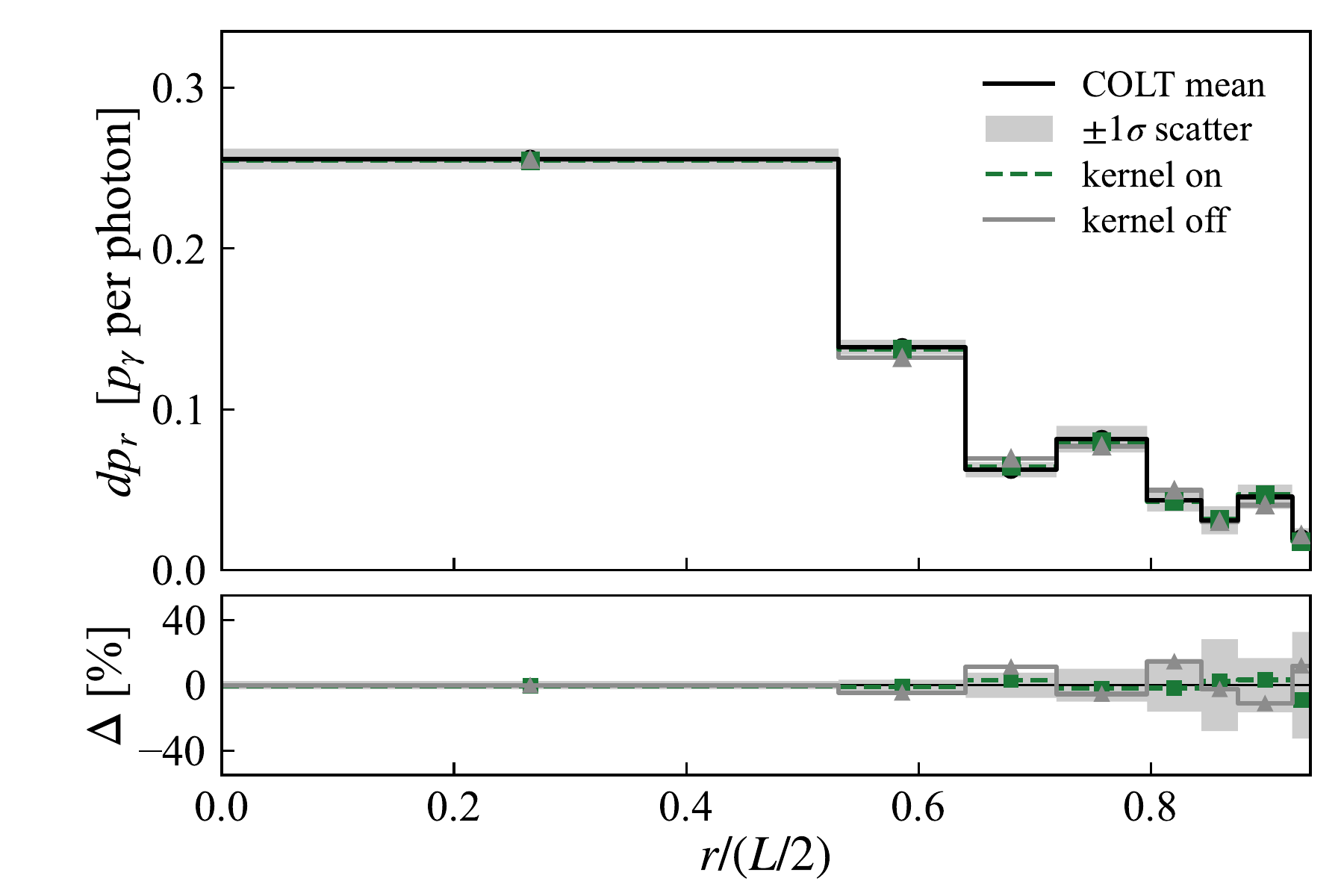}
    \caption{Radial profile of momentum deposited in the cold gas
    of Box 2. The driver with the kernel enabled and disabled is
    compared with the mean of twelve exact \textsc{colt} realizations.
    The shaded band shows the run-to-run scatter.}
    \label{fig:momentum}
\end{figure}

The kernel also recovers how \lya\ radiation interacts with the cold gas, not just the photons that escape. It reproduces the scattering-count distribution, including the high-count tail suppressed by adaptive core skipping (Fig.~\ref{fig:nscat_box2}). Fixed core skipping loses most of the scattering count. The kernel also recovers the path length accumulated in cold gas and the radial profile of momentum deposited there (Fig.~\ref{fig:momentum}). The mean scattering count is underestimated by about 6--10\%, although errors in individual cells can be larger (Appendix \ref{app:accuracy}). These results open the way to calculating radiation pressure from trapped \lya\ in multi-phase gas without following every scattering.

The computational gains are substantial. With the kernel in cold, optically thick cells and delta tracking in thin cells ($\tau_{\max}=10^{-2}$ in Box~1 and $10^{-1}$ in Box~2), our driver runs about 40 times faster than exact \textsc{colt} in Box~1 and about 100 times faster in Box~2 (\S\ref{sec:speedup}). The larger speedup in Box~2 reflects the greater abundance of cold gas and more frequent encounters with optically thick cells. The remaining work is crossing optically thin cells and following individual scatterings in warmer gas, which the kernel does not replace. Delta tracking itself adds no approximation (\S\ref{sec:cube}).

\subsubsection{A cosmological halo}
\label{subsec:TNG50}

We next test the kernel in a cosmological halo from TNG50-1 at $z=2$ \citep{Nelson2019a,Nelson2019b,Pillepich2019}. The gas spans a broad range of densities, temperatures, and velocities, providing an even more demanding test than the turbulent boxes.

We deposit the gas cells of the native Voronoi mesh onto a $295^3$ Cartesian grid ($\Delta x = 566$\,pc) with a cubic-spline kernel whose support radius equals each cell's equivalent radius $r_{\rm eq} = (3m/4\pi\rho)^{1/3}$. The weights are normalized for each gas cell, so gas and neutral hydrogen mass are conserved. An \ion{H}{i}-weighted effective temperature preserves the line-center opacity. The extracted gas is that of the halo's friends-of-friends group, which in most directions ends inside $R_{200c}$. We leave out star-forming gas before regridding, so it contributes neither to the cell densities nor to the temperature weighting. Its temperatures and neutral fractions come from a subgrid two-phase model and do not describe resolved gas, and most cells containing it would lie above the highest optical depth of our table. This gas holds 60\% of the neutral hydrogen in the extracted region and covers sightlines from the source. Our calculation is therefore a controlled test of transport through the remaining halo gas, with the kernel and \textsc{colt} on the same grid. It does not predict the galaxy's observed \lya\ spectrum. We place a point source at the halo potential minimum.

\begin{figure*}
    \centering
    \includegraphics[width=0.9\textwidth]{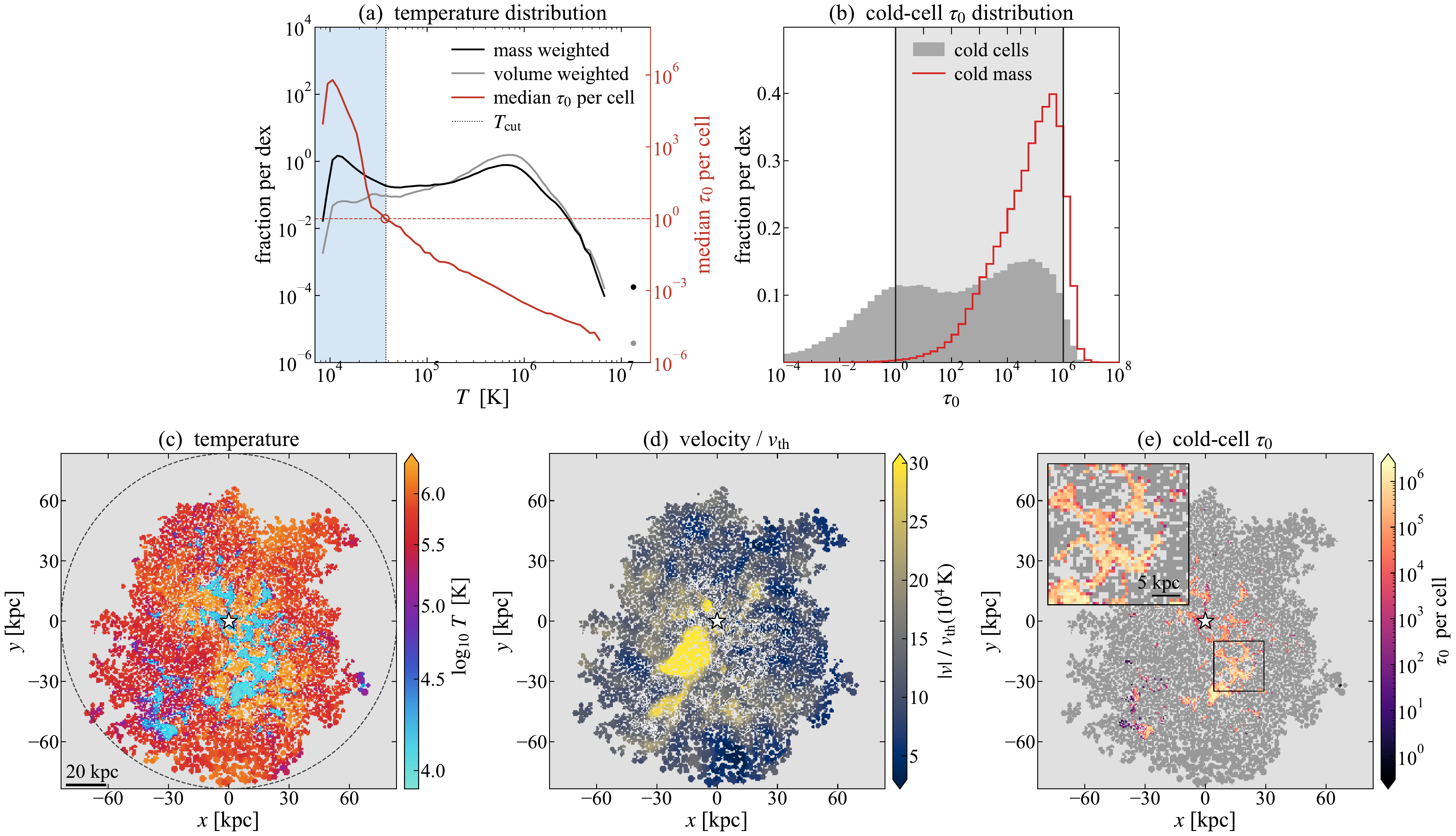}
    \caption{TNG50-1 halo 295 at $z=2$, with
    $\log(M_{200c}/M_\odot)=11.75$ and $R_{200c}=83\,{\rm kpc}$,
    regridded onto a $295^3$ Cartesian grid with 566 pc cells.
    (a) Mass- and volume-weighted temperature distributions and
    median cell optical depth. (b) Cold-cell optical depth
    distributions, weighted by cell count and cold gas mass;
    the shaded region marks the kernel table range.
    (c)--(e) Central slices showing temperature (with cold cells
    outlined and $R_{200c}$ dashed), velocity, and cold-cell
    optical depth. Cold gas is defined by
    $T<3.76\times10^4\,{\rm K}$; it occupies 0.9\% of the volume
    and contains 40\% of the gas mass.}
    \label{fig:tng_snapshot}
\end{figure*}

\begin{figure*}
    \centering
    \includegraphics[width=0.8\textwidth]{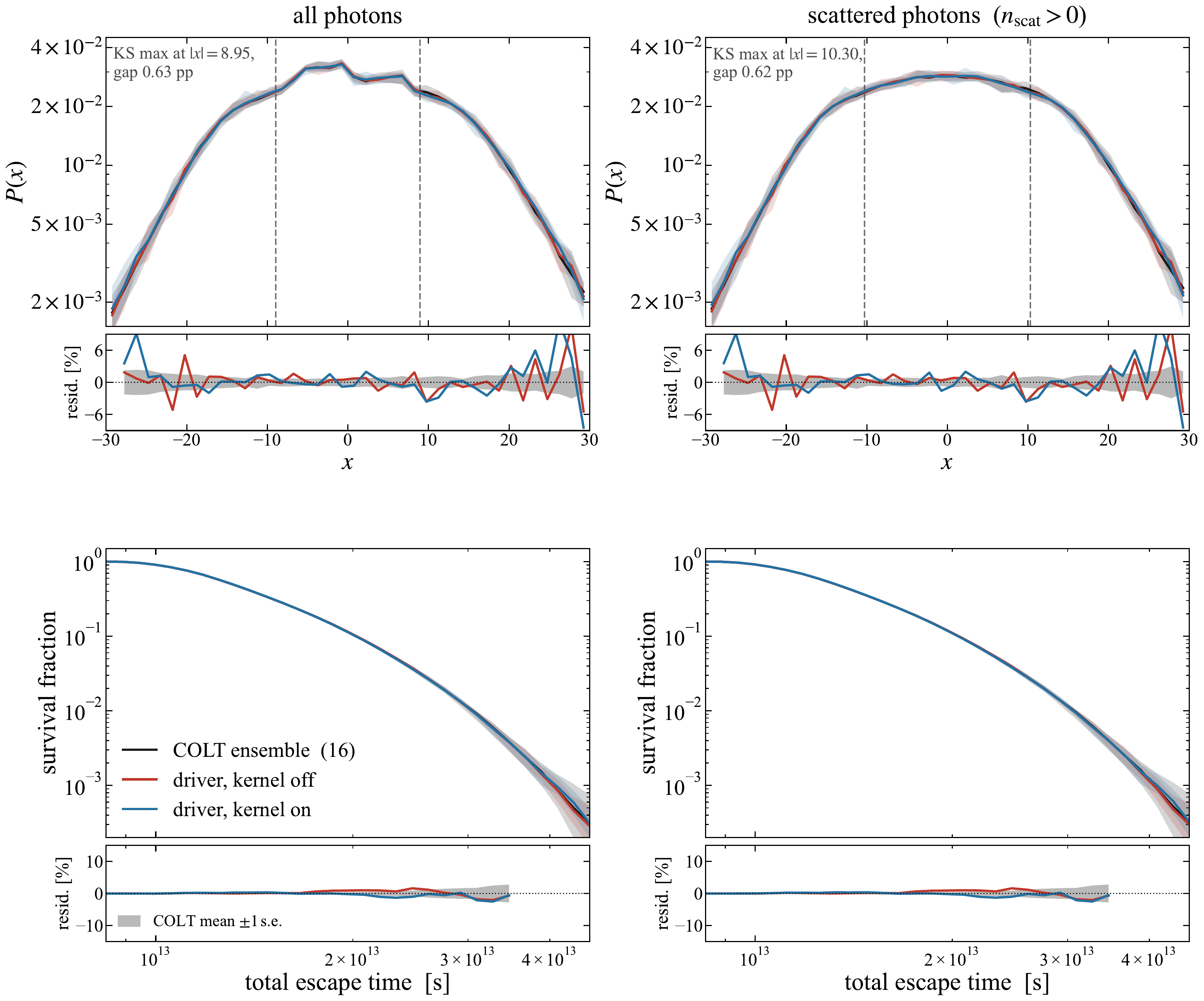}
    \caption{Cube kernel driver compared with exact \textsc{colt}
    in the regridded TNG50 halo, using the same layout as
    Fig.~\ref{fig:turb_spec}. The reference uses sixteen independent
    \textsc{colt} realizations of $2\times10^4$ photons each.
    The largest cumulative differences for the kernel-enabled
    driver are 0.63 percentage points for all photons and
    0.62 percentage points for scattered photons.}
    \label{fig:tng_spec}
\end{figure*}

The kernel again reproduces the emergent spectrum and escape-time distribution within the statistical scatter of exact \textsc{colt} (Fig.~\ref{fig:tng_spec}). It also recovers above 95\% of the total scattering count.

\begin{figure}
    \centering
    \includegraphics[width=\columnwidth]{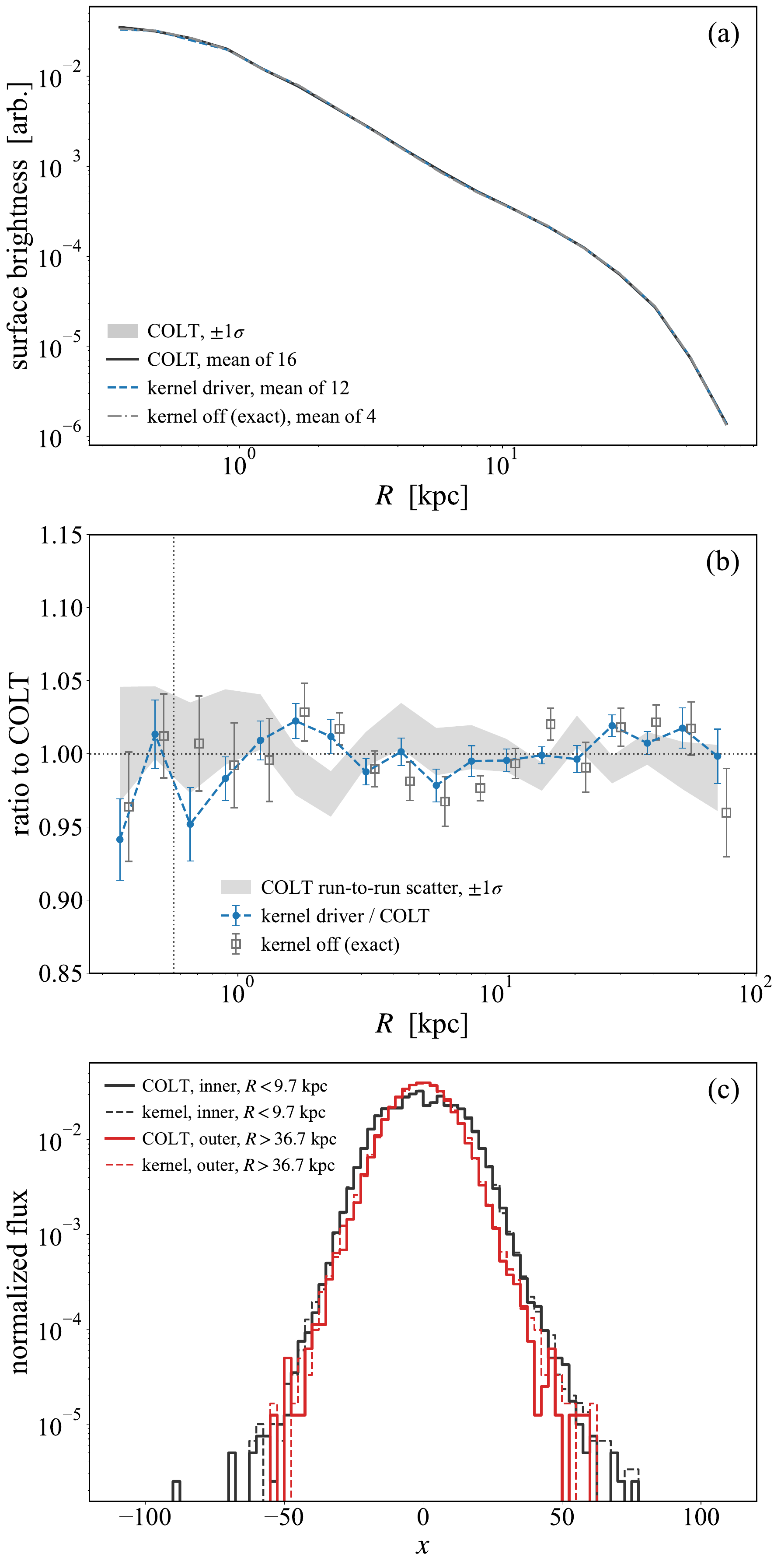}
    \caption{Spatial distribution of escaping \lya\ radiation
    in the regridded TNG50 halo. (a) Surface-brightness profile
    averaged over viewing directions. (b) Ratios to exact
    \textsc{colt} for the driver with the kernel enabled and
    disabled. The vertical dotted line marks one cell width.
    (c) Emergent spectra within $R_{50}$ and beyond $R_{90}$,
    the projected radii enclosing 50\% and 90\% of escaping
    photons, respectively.}
    \label{fig:sbprofile}
\end{figure}

Beyond the integrated spectrum, the kernel also recovers the spatial distribution of escaping photons. Figure~\ref{fig:sbprofile} shows good agreement in the extended surface-brightness profile, although the kernel underestimates the brightness near the center. The radii enclosing 50\% and 90\% of escaping photons agree well, as do the spectra at different projected radii.

On the same Cartesian grid, with the kernel drawing in cold, optically thick cells and delta tracking in thin cells ($\tau_{\max}=10^{-1}$), our driver runs about 400 times faster than exact \textsc{colt}. The speedup depends on the optical depth of individual cells: at higher optical depth, each draw replaces more scatterings. We therefore expect coarser grids to give larger speedups, and finer grids smaller ones, since they require more cell crossings and fewer scatterings per cell.

The representation of the gas also matters for the transport itself. Even exact \textsc{colt} produces different results on the native Voronoi and regridded Cartesian meshes \citep[see also][]{Camps2021}. This difference is separate from the kernel approximation and does not affect our comparison on the same grid.

The results from these very different simulations demonstrate the power of this approach. The same precomputed cube kernel reproduces the emergent spectra and escape times in both turbulent boxes and a cosmological halo, without being calibrated to their observed transport statistics. It also retains useful information about the radiation's interaction with the gas. Achieving this agreement with speedups of two orders of magnitude is the central result of this paper: accurate \lya\ transport through complex multiphase gas, at a small fraction of the computational cost of exact Monte Carlo. 

\subsection{Accuracy and speedup}
\label{sec:speedup}

We have shown that the kernel reproduces Ly$\alpha$ transport through both idealized clumps and complex multiphase gas. We now examine what controls its speedup and how it compares with core skipping. All timings are single-threaded and measured against exact, no-skip \textsc{colt} compiled with full optimization on the same machine.

The speedups are substantial. They range from about $60$ times to tens of thousands in the idealized tests (Table~\ref{tab:speedup}). The largest gain occurs in the aperture problem, where the kernel also avoids expensive ray tracing through the numerical grid. The turbulent boxes and cosmological halo achieve the large speedups reported in \S\ref{sec:sims}. The speedup is set by where exact transport spends its time. In our three simulations, \textsc{colt} spends about 80, 94 and 99.5\% of its run time in the cells the kernel replaces (Box~1, Box~2 and the halo). If a code spends a fraction $f$ of its time in these cells, removing that work alone speeds it up by about $1/(1-f)$, here about 5, 17 and 200. Our driver crosses the remaining cells slightly faster than \textsc{colt}, so with the kernel switched off it spends a larger fraction in the replaced cells. The measured kernel factors are comparable to $1/(1-f)$ of our driver (Table~\ref{tab:breakdown}). This is not a strict limit, since the remaining work also changes when the kernel is switched on. Delta tracking removes most of the remaining work in optically thin gas (\S\ref{sec:cube}). Table~\ref{tab:breakdown} shows how the three factors combine into the total speedups.

\begin{figure}
\centering
\includegraphics[width=\columnwidth]{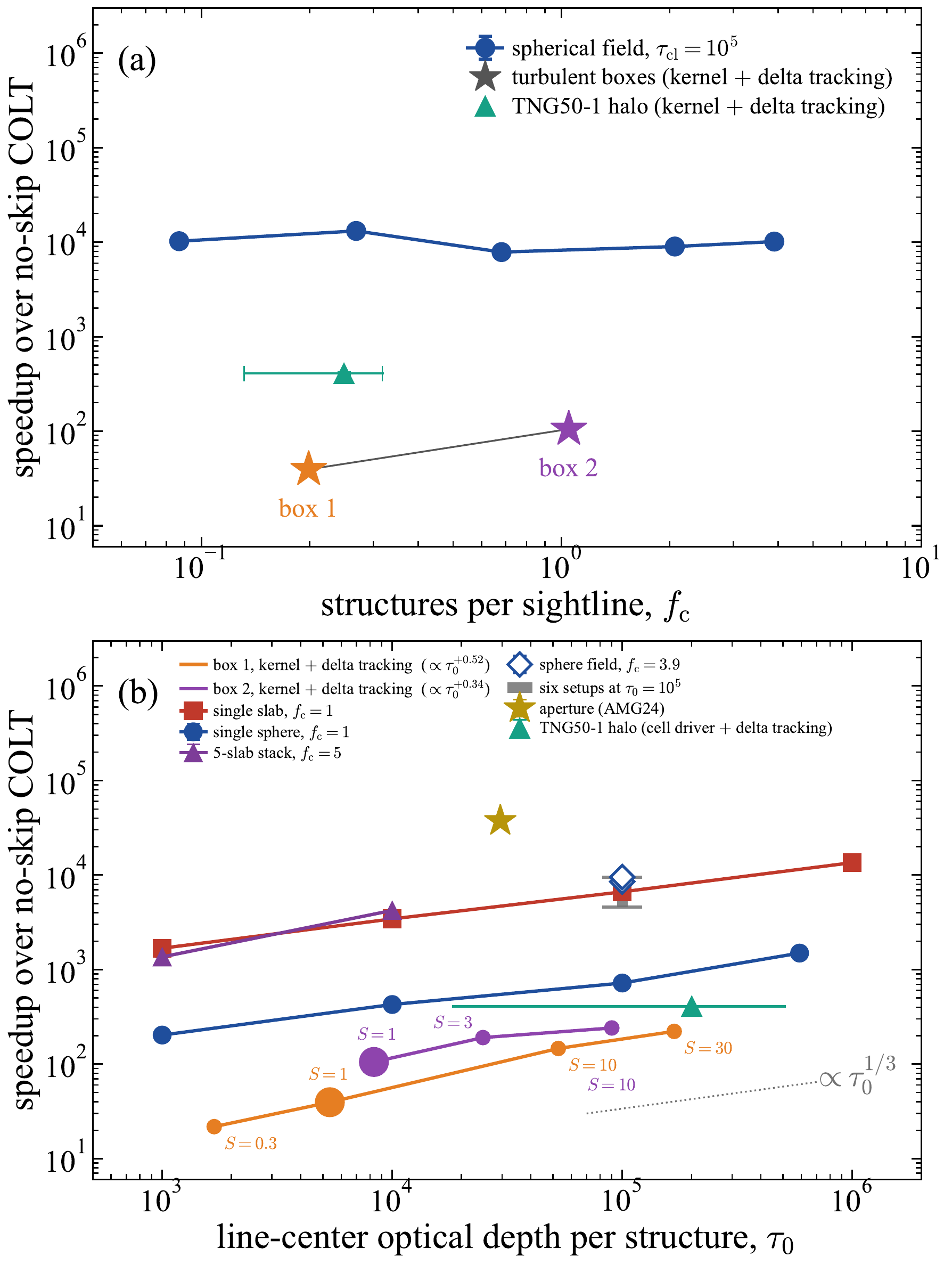}
\caption{Wall-clock speedup relative to exact \textsc{colt} compiled with full optimization. (a) Speedup versus covering factor $f_{\rm c}$ at fixed clump optical depth. (b) Speedup versus line-center optical depth per structure. The dotted line shows $\tau_0^{1/3}$. The boxes and halo use the cube kernel with delta tracking in optically thin cells, while the idealized tests use the slab and sphere kernels.}
\label{fig:speedup}
\end{figure}

What controls the gain? Figure~\ref{fig:speedup} shows that the speedup is nearly independent of the clump covering factor at fixed optical depth. More clumps mean more crossings per photon, which slows exact transport and the kernel driver by about the same factor. The optical depth of each clump matters much more. For isolated slabs and spheres, the speedup grows approximately as $\tau_0^{0.3}$. In the turbulent boxes, the speedup grows as $\tau_0^{0.3}$--$\tau_0^{0.5}$.

\begin{figure}
\centering
\includegraphics[width=\columnwidth]{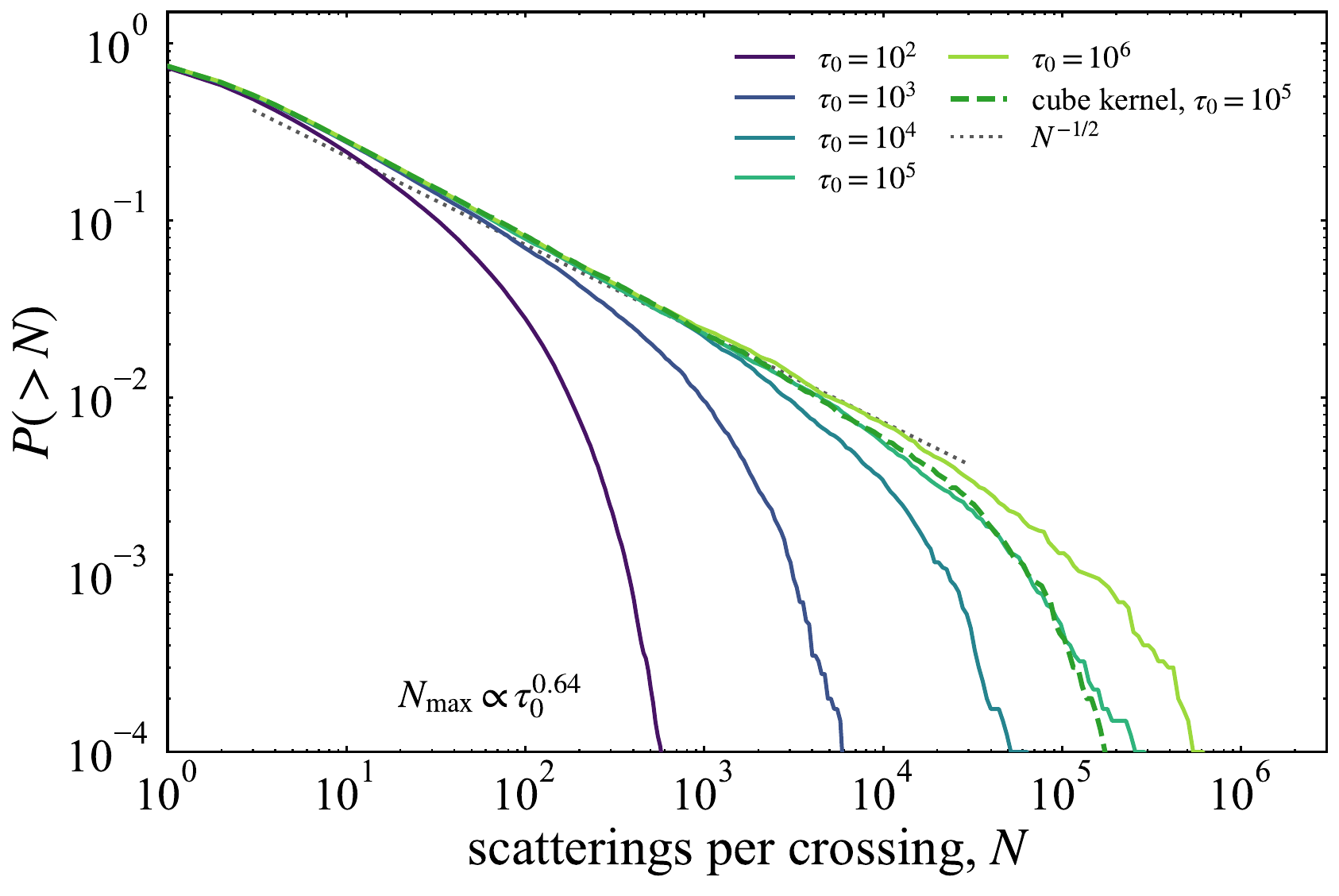}
\caption{Cumulative scattering-count distributions for single
crossings of externally illuminated cubes with
$\tau_0=10^2$--$10^6$. At high optical depth, the
distribution develops an $N^{-1/2}$ tail, with a cutoff
scaling approximately as $\tau_0^{0.64}$.
Dashed: cube-kernel draws at $\tau_0=10^5$.}
\label{fig:nscat}
\end{figure}

The scattering-count distribution helps explain this behavior. Figure~\ref{fig:nscat} shows the number of scatterings during a single crossing of an externally illuminated cube. At high optical depth, the cumulative distribution develops a long $N^{-1/2}$ tail, cut off at $N_{\max}\propto\tau_0^{0.64}$ between $\tau_0=10^4$ and $10^6$. The mean number of scatterings is dominated by this tail and therefore grows approximately as $N_{\max}^{1/2}\propto\tau_0^{1/3}$. This is close to the scaling of the speedup measured for simple, reflection-dominated geometries. In Box~1, photons also penetrate walls several cells thick. These longer passages contribute more scattering work, giving a steeper dependence on optical depth. In Box~2, the driver's cost also grows with optical depth, so the speedup rises more slowly.

The kernel tables are built only once and reused throughout the calculation. The sphere table requires about 8 core-hours to construct. Including this cost, the kernel becomes faster than direct Monte Carlo after about $2\times10^5$ photons. For typical production runs, the table-building cost is small. Table~\ref{tab:speedup} gives the wall-clock and event-count speedups for the individual tests.

\begin{table}
\centering
\setlength{\tabcolsep}{4pt}
\caption{Speedups relative to exact \textsc{colt} compiled with full optimization. The event-count speedup is the number of exact scatterings divided by the number of kernel draws per photons. Wall-clock speedups use single-threaded timings and exclude startup and table-loading costs. For the more expensive tests, runtimes per photon are compared using runs of different lengths. Statistical uncertainties are below 5\%.}
\label{tab:speedup}
\begin{tabular}{lccc}
\hline
setup & $\tautot$ & event count & wall clock \\
\hline
single slab ($\mu_{\rm in}=1$) & $10^3$ & $1.6\times10^2$ & $1.7\times10^3$ \\
single slab ($\mu_{\rm in}=1$) & $10^6$ & $1.5\times10^3$ & $1.4\times10^4$ \\
five-slab stack ($\mu_{\rm in}=1$) & $10^3$ & $2.8\times10^2$ & $1.4\times10^3$ \\
five-slab stack ($\mu_{\rm in}=1$) & $10^4$ & $6.5\times10^2$ & $4.2\times10^3$ \\
single sphere ($b=0.5$) & $10^3$ & $7.8\times10^1$ & $2.0\times10^2$ \\
single sphere ($b=0.5$) & $5.9\times10^5$ & $8.5\times10^2$ & $1.5\times10^3$ \\
cube field$^{a}$ & $10^5$ & $6.9\times10^3$ & $5.9\times10^1$ \\
sphere field (non-overlap) & $10^5$ & $1.1\times10^4$ & $8.5\times10^3$ \\
sphere field (Poisson) & $10^5$ & $1.2\times10^4$ & $9.5\times10^3$ \\
sphere field, mixed $\taucl$ & $10^3$--$10^6$ & $1.2\times10^4$ & $1.1\times10^4$ \\
moving spheres, $v_{\max}=50\kms$ & $10^5$ & $1.0\times10^4$ & $8.2\times10^3$ \\
moving spheres, $v_{\max}=500\kms$ & $10^5$ & $4.0\times10^3$ & $6.0\times10^3$ \\
moving spheres, $\sigma_v=50\kms$ & $10^5$ & $6.2\times10^3$ & $5.9\times10^3$ \\
moving spheres, $\sigma_v=150\kms$ & $10^5$ & $3.7\times10^3$ & $4.6\times10^3$ \\
aperture (AMG24) & $2.95\times10^4$ & $6.4\times10^3$ & $3.7\times10^4$ \\
\hline
\end{tabular}
\par\smallskip
{\footnotesize $^{a}$Timed with the grid driver used for the simulations. This driver does not apply the kernel to photons emitted into a cold cell or reflected back into one by the sides of the slab. Most of its steps go to following these photons exactly, so its wall-clock speedup is far below its event-count speedup.}
\end{table}

\begin{table}
\centering
\caption{Speedup of our driver over exact \textsc{colt} in the simulations, split into three factors. The driver factor compares \textsc{colt} with our driver with the kernel and delta tracking off; the kernel factor compares that run with the kernel on; the delta-tracking factor compares the kernel run without and with delta tracking. Their product is the total speedup. $f$ is the fraction of run time spent in the cells the kernel replaces.}
\label{tab:breakdown}
\begin{tabular}{lccc}
\hline
 & Box 1 & Box 2 & Halo \\
\hline
$f$, \textsc{colt} & 0.80 & 0.94 & 0.995 \\
$f$, our driver & 0.88 & 0.988 & 0.997 \\
$1/(1-f)$, our driver & 8.4 & 86 & 290 \\
\hline
Driver & 1.25 & 1.11 & 1.08 \\
Kernel & 10.5 & 77 & 337 \\
Delta tracking & 2.99 & 1.23 & 1.12 \\
Total & 39 & 105 & 408 \\
\hline
\end{tabular}
\end{table}

\begin{figure*}
\centering
\includegraphics[width=0.75\textwidth]{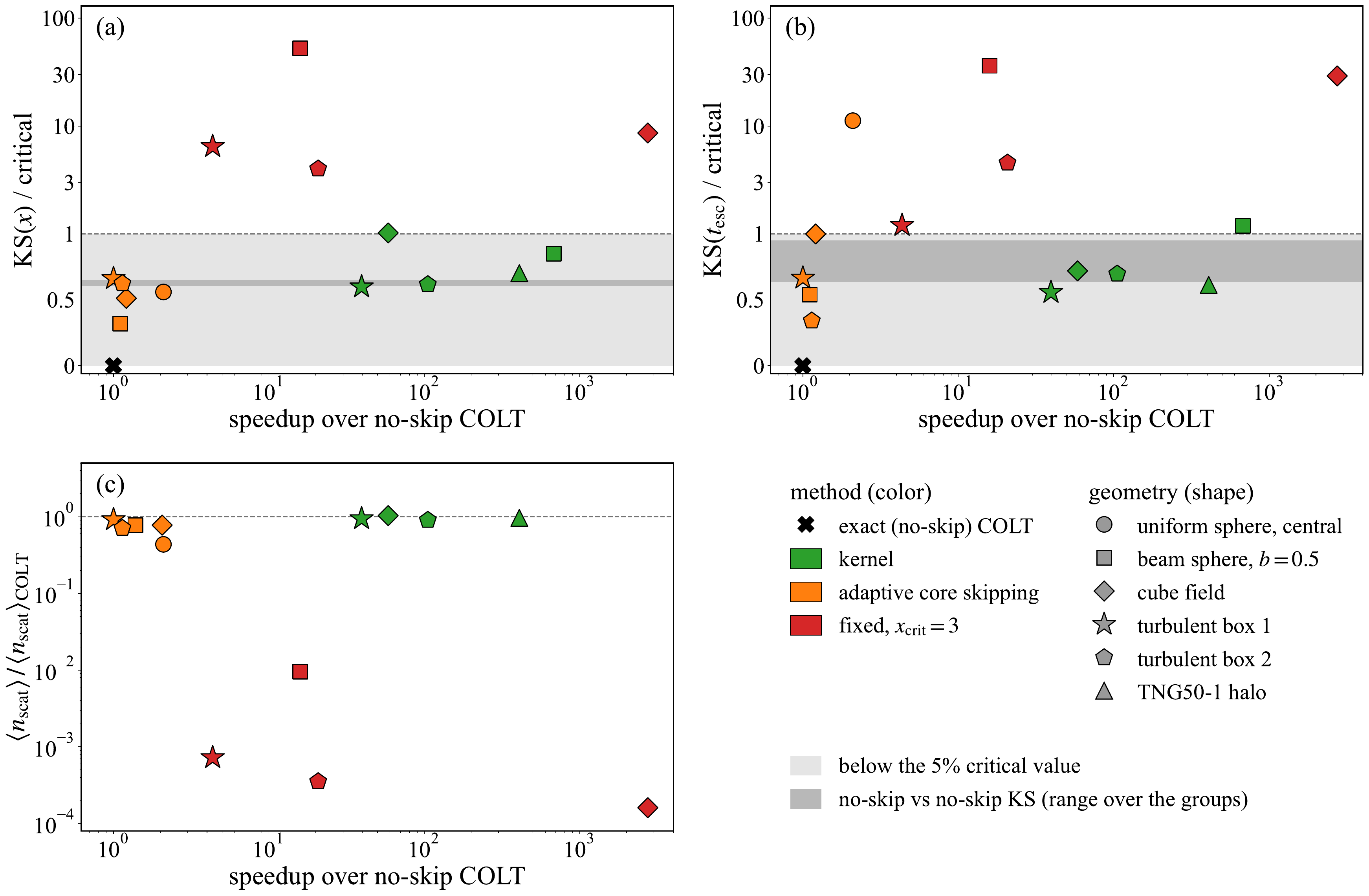}
\caption{Accuracy versus wall-clock speedup relative to exact \textsc{colt}. Panels (a) and (b) show the KS distances of the emergent spectrum and escape-time distribution, normalized by the 5\% critical value. Panel (c) shows the mean scattering count relative to exact transport. The light shaded region marks distances below the critical value; the darker band shows the range from comparisons between independent exact runs. The adaptive core skipping points for the beam-illuminated sphere and the cube field are slightly offset horizontally to avoid overlap in Panel (c). The kernel points for the boxes and the halo include delta tracking.}
\label{fig:accuracy}
\end{figure*}

Speed alone is not sufficient. Figure~\ref{fig:accuracy} compares accuracy and speedup across
our tests. For most cases, the differences in spectra and
escape-time distributions between the kernel and exact
\textsc{colt} fall below the 5\% significance threshold
of a KS test, even at very large speedups.
The exceptions are the escape time of the beam-illuminated sphere, where \textsc{colt} represents the sphere on a Cartesian grid while the kernel treats it as smooth (Appendix~\ref{app:grid}).

Fixed core skipping can also be fast, but often distorts the emergent spectrum and loses most of the scattering count. Adaptive skipping performs better, but achieves much smaller speedups in our tests. The kernel offers a more favorable tradeoff: it accelerates transport while preserving both the escaping radiation and useful information about the scattering history.

\section{Discussion}
\label{sec:discussion}

The kernel both accelerates the calculation of escaping Ly$\alpha$ radiation, and retains information about what happens to photons inside optically thick gas. We first compare the kernel with other acceleration methods (\S\ref{subsec:comparison}). We then discuss how this can be used to calculate radiation pressure (\S\ref{sec:interior}) and Ly$\alpha$ pumping (\S\ref{sec:pumping}), before turning to the limitations of our implementation (\S\ref{subsec:limit}) and the effects of clump surfaces (\S\ref{sec:surface}).

\subsection{Comparison with other acceleration methods} 
\label{subsec:comparison}

Given the cost of \lya radiative transfer, several acceleration 
methods have been developed. We briefly review these methods 
before discussing their respective regimes of applicability.

Core skipping (\S~\ref{sec:whydraw}) bypasses scatterings in the 
line core, where the mean free path is short, by forcing photons 
into the wings through sampling the scattering atom's velocity 
from a truncated Gaussian \citep{Ahn2002}. The idea goes back 
to \citet{AveryHouse1968}, who replaced core scatterings by a 
precomputed mean displacement. In adaptive (or dynamic) core 
skipping, the extent of the frequency range skipped depends on 
the optical depth of the surrounding gas 
\citep{Ahn2002,Tasitsiomi2006,Laursen2009,Smith2015}. This 
method is commonly used when post-processing hydrodynamical 
simulations, e.g., in the codes \textsc{colt} \citep{Smith2015}, 
\textsc{tlac} \citep{Gronke2018}, \textsc{rascas} 
\citep{MichelDansac2020}, and \textsc{thor} \citep{Byrohl2025}.

\citet{Smith2018} introduced resonant discrete diffusion Monte 
Carlo (rDDMC), in which photon packets in optically thick cells 
`leak' between neighboring spatial cells and frequency bins, 
with rates derived from diffusion approximations in both space 
and frequency. The computational cost is then governed by these 
transitions rather than by individual scatterings. 
\citet{Smith2018} report speedups of $10^2-10^6$ over 
core-skipped Monte Carlo radiative transfer in idealized 
setups, and $\sim 1-10^3$ in more realistic setups.

A different route was taken by \citet{Nebrin2026}, who evolve 
the first two angular moments of the radiation field using 
the M1 closure \citep{Levermore1984} on a frequency grid, 
coupled with Fokker--Planck diffusion in frequency. This 
enabled multi-dimensional \lya radiation-hydrodynamical 
simulations. The moment approach is free of Monte Carlo noise 
and about two orders of magnitude faster than Monte Carlo 
radiative transfer in their benchmarks.

Our method instead builds on the coarse-graining approach of 
\citet{Hansen2006}, who replaced scatterings within opaque clumps 
by a single `surface scattering', with the exit direction and 
frequency (and absorption probability) drawn from fits to 
Monte Carlo results. Similarly, \citet{Tasitsiomi2006} and \citet{Laursen2009} 
replaced transfer through very optically thick cells 
($a\tau_0 \gtrsim 2\times 10^3$) by draws of the exit frequency 
(based on the analytical solution of \citet{Neufeld1990}), 
direction, and position. These quantities were sampled 
independently, and internal quantities were not retained. \citet{McClellan2022} noted the possibility of sampling photon escape properties from distributions instead of following every scattering.
Our approach relaxes the opaque-clump assumption of 
\citet{Hansen2006} and samples the joint distribution of 
exit properties and internal quantities.

Which method is most appropriate depends on the structure of 
the gas, the dominant transport regime, and the radiation 
quantities of interest. While we have not benchmarked all 
these methods on identical problems, their underlying 
approximations suggest several distinct strengths and tradeoffs.

\begin{itemize}

\item \textbf{Adaptive core skipping: efficient prediction
of emergent radiation.} When the escaping radiation is the
primary quantity of interest, adaptive core skipping offers
a relatively simple and widely implemented acceleration
scheme. It requires no precomputed tables and can readily
be used with existing Monte Carlo implementations of
additional physical processes. Its speedup depends on how
aggressively core scatterings can be skipped without altering
the transport statistics of interest. Internal quantities
needed to calculate \lya pumping and radiation pressure are
generally not preserved \citep{Lorinc2025,Kasiri2026}, and
even the emergent spectrum can be affected in multiphase gas
(cf. \S\S~\ref{sec:whydraw} and \ref{sec:speedup}).

\item \textbf{rDDMC: diffusion-dominated transport through
extended optically thick regions.} Where spatial and frequency
diffusion are accurate approximations, rDDMC can achieve very
large speedups without constructing extensive lookup tables.
This is particularly advantageous at very high optical depths,
where training kernels becomes increasingly expensive.
Hybrid rDDMC schemes combine the efficiency of diffusion
with ordinary Monte Carlo transport in regions of low optical
depth. A particular challenge is the treatment of externally
illuminated clumps, where photons can reflect from shallow
surface layers that must either be resolved or treated through
an approximate boundary condition. Furthermore, in the
implementation of \citet{Smith2018}, the line core is
represented by a single frequency bin, which can make
velocity-induced red--blue peak asymmetries difficult to
reproduce.

\item \textbf{M1 moment methods: radiation feedback in the
diffusion and unidirectional free-streaming limits.} Evolving the radiation
moments directly avoids Monte Carlo sampling noise and
provides a natural framework for coupling radiation to
hydrodynamics, as demonstrated by \citet{Nebrin2026}.
This is particularly attractive when the radiation energy
density and force, rather than detailed angular distributions,
are the principal quantities of interest. The accuracy depends
on the angular closure and the treatment of frequency
redistribution. The Fokker--Planck approximation adopted by
\citet{Nebrin2026} can introduce errors in the radiation force
at intermediate optical depths \citep{Nebrin2026,Lorinc2025}.
The M1 closure also cannot fully capture the angular structure
of crossing beams \citep{Rosdahl2013,RosdahlTeyssier2015,Wunsch2024},
which can be important where incident and reflected radiation
coexist, such as at clump surfaces.

\item \textbf{Coarse-grained transport kernels: multiphase media
with large, sharp contrasts in optical depth.} Our method is
particularly well suited to media where photons repeatedly
transition between ballistic transport in optically thin gas
and scattering in optically thick gas. Although a clump may
be very optically thick overall, an incident photon can reflect
from a shallow surface layer where spatial diffusion is not a
good approximation. Other photons penetrate deeply or are
transmitted. Our kernels directly sample these outcomes,
requiring neither a diffusion approximation within the structure
nor a diffusion-based boundary condition at its surface. They also retain photon-level angular information 
not captured by moment closures and internal quantities not 
generally preserved by core skipping. 
By retaining the joint statistics of the photon exit state
and the quantities accumulated within the gas, the method
is attractive when both the escaping radiation and its
interaction with the gas are of interest. The tradeoff is
the cost of constructing the tables and the dependence of
accuracy on their coverage and resolution. Additional gas
properties or physical processes may require additional
training, and quantities within each kernel element are
not spatially resolved (cf. \S~\ref{subsec:limit}).

\end{itemize}

These regimes of applicability are not mutually exclusive.
Coarse-grained kernels could, for example, serve as sub-grid
models or boundary conditions for dense clumps within diffusion
or moment-based schemes. The internal radiation quantities
retained by our kernels also provide a basis for future
extensions to coupled radiation hydrodynamics. Other
acceleration techniques can be combined with these methods.
For example, our use of delta tracking accelerates propagation
through optically thin gas, complementing the kernel
acceleration of scattering in optically thick gas.

Further gains can be obtained by making better use of modern 
hardware. Most Monte Carlo codes are parallelized, often 
with near-ideal scaling (e.g., \citealp{MichelDansac2020}), 
and \citet{Byrohl2025} presented the GPU-accelerated code 
\textsc{thor}, which achieves speedups of $\sim 10-20$ 
compared to CPUs in idealized setups and $\sim 6$ when 
post-processing cosmological simulations. Hardware 
acceleration is complementary to the algorithmic acceleration 
explored here. Smarter sampling and interpolation techniques 
(as used for \lya emulators; e.g., 
\citealp{GurungLopez2022,LiZheng2025}) could also improve 
the accuracy and efficiency of our method.

\subsection{Radiation quantities inside the gas}
\label{sec:interior}

The emergent spectrum alone cannot tell us how much Ly$\alpha$ radiation is trapped or how strongly it interacts with the gas. Core skipping removes scatterings that contribute to the radiation energy density, momentum transfer, and excitation rate. Analytic corrections can recover some of these quantities in simple geometries, but have not fully recovered the radiation force \citep{Lorinc2025}.

Our kernel method retains the accumulated path length, residence time, and scattering count during each crossing. The incoming and outgoing photon momenta also give the net momentum transferred to the gas. These quantities allow us to estimate the radiation energy density, force, and scattering rate in complex configurations, without resolving individual scatterings.

Our tests bear this out. In a uniform sphere, the core-visit kernel accurately reproduces the radial radiation energy density. The radiation force inferred from this profile also agrees with exact transport, while core skipping substantially underestimates both. In the turbulent boxes, we test momentum transfer directly. The cube kernel reproduces both the total momentum deposited in cold gas and its radial distribution. The accumulated path length also agrees with exact transport. These results open the way to efficient calculations of trapped Ly$\alpha$ radiation pressure in multiphase gas.

The scattering counts in our current implementation are somewhat less accurate than the emergent spectra and escape times, but still far more accurate than those obtained with core skipping (Fig.~\ref{fig:accuracy}c). The total count is underestimated by less than 10\% in the turbulent boxes and by about 4\% in the halo, although errors in individual cells can be larger. This potentially matters for applications such as Ly$\alpha$ pumping, where the local scattering rate determines the excited hydrogen population (\S\ref{sec:pumping}). The errors arise mainly from the discrete optical-depth lookup and temperature rescaling. Finer tables, with temperature as an additional input, should improve the accuracy. The nodes can also be selectively placed on where they matter the most. Exact transport through a representative simulation shows which optical depths, frequencies and angles photons sample, and where the crossing statistics change rapidly. Then the nodes can be concentrated there and spaced more widely elsewhere. For temperature, they would be densest near $10^4$~K, where most cold gas lies. We leave these refinements to future work.

\subsection{Ly$\alpha$ pumping and Balmer signatures}
\label{sec:pumping}

Each Ly$\alpha$ scattering excites a hydrogen atom to $n=2$. The scattering rate therefore helps determine the excited-state population, together with collisions and radiative de-excitation. Our kernel provides the scattering statistics needed to calculate this pumping rate, while also predicting the escaping radiation. This makes it possible to connect the observable Ly$\alpha$ spectrum to the radiation trapped within the gas. The same quantities set the \lya\ pumping of the 21-cm transition \citep{Wouthuysen1952,Field1958,Semelin2007,ChuzhoyZheng2007,SeonKim2020} and the photodissociation of molecules by \lya\ \citep{BethellBergin2011}.

An interesting and particularly timely application is to little red dots (LRDs) \citep{Greene2024,Matthee2024,Kocevski2025}. Their broad Balmer emission, absorption lines, and Balmer breaks may arise from a large population of hydrogen in $n=2$ \citep{Furtak2024,Juodzbalis2024,Naidu2025,deGraaff2025,Matthee2026}. Producing the Balmer break typically requires an excited-hydrogen column $N_2\sim10^{17}\,{\rm cm^{-2}}$. Collisions can populate this level in very dense gas, with $n_{\rm H}\gtrsim10^9\,{\rm cm^{-3}}$, while trapped Ly$\alpha$ radiation may achieve the same effect at lower densities \citep{InayoshiMaiolino2025,Ji2025,Kaaz2026}. Distinguishing collisional and radiative excitation is essential for interpreting the gas conditions in LRDs.

The broad Ly$\alpha$ emission of Abell2744-QSO1 has also been interpreted in terms of a clumpy gas envelope \citep{Tang2026}. In this picture, photons repeatedly reflect from dense clumps rather than diffusing through the full gas column. \citet{Chang2026} suggested that such clumpy structure is common in LRDs and explained the apparently different optical depths of H$\alpha$, H$\beta$ and the Balmer break. Individual clumps with columns of $\sim10^{22}\,{\rm cm^{-2}}$ would allow an incident photon to scatter $\sim10^6$ times. Following every scattering throughout such an envelope is prohibitively expensive.

Our method offers a two-scale approach. Kernel draws efficiently follow photons through the clumpy envelope, determining the radiation incident on each clump. Detailed transfer calculations within individual clumps can then determine the pumping rate as a function of depth, coupled to the hydrogen level populations. This would allow the escaping Ly$\alpha$ spectrum and Balmer features to be modeled within the same physical framework. We leave this application to future work.

\subsection{Implementation limits and extensions}
\label{subsec:limit}

Most of the limitations identified here arise from our implementation, rather than from the coarse-graining approach itself. For a uniform gas element, the joint distribution of crossing outcomes is determined by the photon's incident state and the gas properties. Sampling this distribution accurately reproduces the transport statistics without following individual scatterings. Our current tables approximate this distribution using a finite set of entry frequencies, angles, positions, and optical depths.

An attractive extension is to construct kernels recursively. Instead of following every scattering in a very optically thick cube, we could divide it into smaller cubes and use their precomputed kernels to generate the crossing statistics of the larger cube. This could greatly reduce the cost of training kernels for optically thick cells in hydrodynamic simulations. Our first test of this approach, using a uniform cube divided into $10^3$ smaller cells, reproduces the exit-frequency distribution but not the path-length or exit-position distributions. One likely source of error is our coarse sampling of entry positions: when a sampled exit point falls outside a cell, we move it back onto the exit face. Finer sampling of entry positions could improve the accuracy, but recursive kernel construction remains to be validated. We leave this for future work. 

The tables are also constructed at a single temperature. We apply them to other temperatures by matching $a\tau_0$, which approximately preserves the emergent frequency distribution near $10^4$~K but introduces errors in scattering counts. Far from $10^4$~K, the emergent spectrum would also be affected. The nearest-node lookup adds further errors, particularly for cells between optical-depth nodes or beyond the table limits, $\tau_0>10^6$ and $|x|>20$, where the last node is used (Appendix~\ref{app:accuracy}). Each node also holds a finite number of training outcomes, so its mean scattering count carries a sampling error that additional draws cannot remove. These approximations explain much of the scattering-count bias discussed in \S\ref{sec:interior}. Finer tables, with temperature as an additional input, should improve the accuracy. This will be particularly useful for applications requiring local scattering rates, such as Ly$\alpha$ pumping.

A separate extension is to include photon destruction. All our tests assume conservative Ly$\alpha$ scattering, but dust can absorb photons before they escape. \citet{Hansen2006} already included dust absorption in their surface-scattering approach. For uniform, purely absorbing dust, the path lengths stored by our kernel could be used to assign photon survival probabilities. More generally, the kernel could be extended to include absorption as an additional outcome, with new tables incorporating the dust properties. This would allow us to predict both escaping Ly$\alpha$ radiation and the effects of dust on the trapped radiation field.

Furthermore, to construct mock images and spectra, each scattering can contribute to a chosen observer direction, weighted by the probability of scattering toward the observer and escaping without further interactions \citep{YusefZadeh1984,Laursen2009}.
Each contribution requires tracing a ray through the gas at the photon's new frequency. 
In optically thick regions, many rays have negligible contributions but still require expensive calculation. Our kernel could potentially reduce this cost by replacing peeling at individual scatterings with an effective contribution from each clump crossing, using the stored distribution of exit positions, frequencies, and directions. 
Constructing an effective estimator needs the exit distribution toward the observer. We leave its implementation and validation to future work.

Our timings use a single thread, although the driver can run photons in parallel. Delta tracking proposes collisions at the same rate, $k_{\max}$, in all thin cells. A rate adapted to the local gas would allow longer steps through the thinnest regions and further speedups. Our calculations also treat each snapshot as static, neglecting the evolution of the gas. This approximation breaks down if photon escape times become comparable to hydrodynamic timescales. Where \lya\ radiation pressure is dynamically important, the transfer must instead be coupled to the hydrodynamics, as in the recent \lya\ radiation-hydrodynamics simulations of \citet{Nebrin2026}. Finally, the mean-field clump driver needs a higher encounter rate when compared with gridded spheres, because their staircase surfaces add crossings (Appendix~\ref{app:grid}). The cube field, where both calculations use the same cells, needs no such correction. We discuss the physical significance of surface geometry below.

\subsection{The role of clump surface structure}
\label{sec:surface}

Our clump tests reveal a potentially important property of Ly$\alpha$ transport: the shape of a cloud's surface can matter, even at fixed optical depth and covering fraction. In exact \textsc{colt} calculations, a sphere represented on a Cartesian grid reflects about 30\% more photons than a smooth sphere. Its emergent spectrum also differs near line center. These differences persist over the range of grid resolutions tested (Appendix~\ref{app:grid}). Thus, most of the difference between our smooth-sphere kernel and the gridded reference calculations comes from the geometry of the reference itself. Where both calculations use the same cells, as in the cube field, chained kernel draws agree with exact transport to within a few percent (\S\ref{sec:randsphere}).

The reason is that Ly$\alpha$ photons near line center have extremely short mean free paths. Each step of a staircase surface acts as an optically thick wall. Photons can reflect from one step and immediately encounter another, increasing the number of surface interactions. In the line wings, where the mean free path is longer, the distinction becomes less important and the gridded calculation converges toward the smooth-sphere result.

Real cold gas does not have smooth boundaries. Turbulent mixing layers produce highly corrugated surfaces with multi-scale fractal structure \citep{Fielding2020}. Such structure could change the number of encounters, the frequency redistribution, and the escape of Ly$\alpha$ photons, even when the column density and covering fraction remain unchanged.

Our staircase surfaces are numerical constructs, not models of physical turbulence, so their quantitative effects cannot be directly applied to real clouds. Nevertheless, they reveal a potentially important sensitivity of resonant transport to surface structure. Besides optical depth and covering fraction, the small-scale geometry of cold-gas boundaries may be another important factor shaping Ly$\alpha$ spectra.

\section{Conclusions}
\label{sec:conclusions}

We have developed a fast Monte Carlo method for Ly$\alpha$ transfer through optically thick gas. Building on the coarse-graining approach of \citet{Hansen2006}, we replace the many scatterings within a clump or grid cell with a single draw from a precomputed distribution of crossing outcomes. Each draw gives the photon's exit position, frequency, and direction, together with the time, path length accumulated inside the gas, and can also return its scattering count. These quantities are sampled jointly, preserving their correlations. Unlike the original opaque-clump approximation, our method includes both reflection and transmission.

Tests with idealized clumps show that these draws can be chained to reproduce transport through complex geometries. They capture the transition from reflection off clump surfaces to transmission through them as the covering factor increases. They also reproduce escape through openings in opaque gas and the effects of bulk and random clump motions. The speedup reaches a few times $10^4$ over exact Monte Carlo transport.

Our main result is the successful application to hydrodynamic simulations. Using the same library of precomputed cube kernels spanning a range of optical depths, we reproduce the emergent spectra and escape-time distributions of two turbulent multiphase boxes and a regridded cosmological halo. The halo's extended surface-brightness profile is also recovered. Importantly, the method reproduces the accumulated path length and momentum deposited in cold gas in the turbulent boxes. It also recovers the total scattering count to within $\sim10\%$ in the boxes and $\sim4\%$ in the halo, although errors in individual cells can be larger. These results require no calibration to the emergent observables of the individual simulations.

The computational gains are striking: speedups of $\sim 40$–$100$ in the turbulent boxes and $\sim 400$ in the halo. The kernel eliminates expensive scattering histories in optically thick cells, where a small fraction of cell crossings accounts for most of the scattering work. In optically thin gas, delta tracking uses an upper bound on the opacity to sample scattering locations by rejection sampling, avoiding cell-by-cell optical depth integration without introducing any approximation. The kernel speedup increases with the optical depth of individual cells, while remaining nearly independent of covering factor in our idealized clump tests. Together, these techniques make it possible to calculate both escaping Ly$\alpha$ radiation and its interaction with multiphase gas at a fraction of the usual computational cost.

The present implementation can be improved through finer kernel tables and more accurate treatment of temperature and entry position. Our tests also neglect photon destruction by dust. These extensions would broaden the method's application to radiation feedback and Ly$\alpha$ pumping, including models of the Balmer features of little red dots.

Our calculations also reveal an interesting sensitivity to the geometry of cold gas. Even exact Monte Carlo transfer through smooth and Cartesian-gridded spheres gives different results near line center, despite their identical nominal optical depths and covering fractions. This suggests that the corrugation of cold-gas surfaces may be another important factor shaping Ly$\alpha$ transport, beyond column density and covering fraction.

Our method advances the state of the art in accelerated
Ly$\alpha$ transfer by combining large computational
speedups with accurate predictions of both escaping
radiation and its interaction with the gas. It provides
a powerful new approach to radiative transfer in
complex multiphase media, opening the way to efficient
calculations of Ly$\alpha$ trapping, momentum transfer and
radiative pumping. 

\section*{Acknowledgments}
We thank Todd Thompson for encouraging us to revisit \lya\ transport, Chris Byrohl for helpful discussions and suggestions, and Seok-Jun Chang and Aaron Smith for helpful comments on the manuscript. We thank Zirui Chen for sharing the simulations of turbulent multi-phase boxes used in \S\ref{sec:turbulent-boxes}. We used the generative AI tool Claude (Anthropic) to help edit the text and to debug analysis code. NL and SPO acknowledge NSF grant AST240752 for support. 
MG thanks the European Union for support through ERC-2024-STG 101165038 (ReMMU).

\section*{Data Availability}
The kernel tables and the driver code used in this work will be made publicly available upon publication. The TNG50 simulation data are publicly available \citep{Nelson2019a}. Other data underlying this article will be shared on reasonable request to the corresponding author.

\input{refs.bbl}

\appendix
\section{Effects of Cartesian staircase boundaries}
\label{app:grid}

The spherical-clump tests compare two representations of the same nominal geometry. The kernel tables are constructed using \textsc{colt}'s spherical grid, which preserves smooth clump boundaries. In the sphere-field calculations of \S\ref{sec:m2w} and \S\ref{sec:movingresults}, exact \textsc{colt} instead represents each sphere on a Cartesian grid, giving it a staircase surface. We test how this difference affects Ly$\alpha$ transport.

\begin{figure}
\centering
\includegraphics[width=\columnwidth]{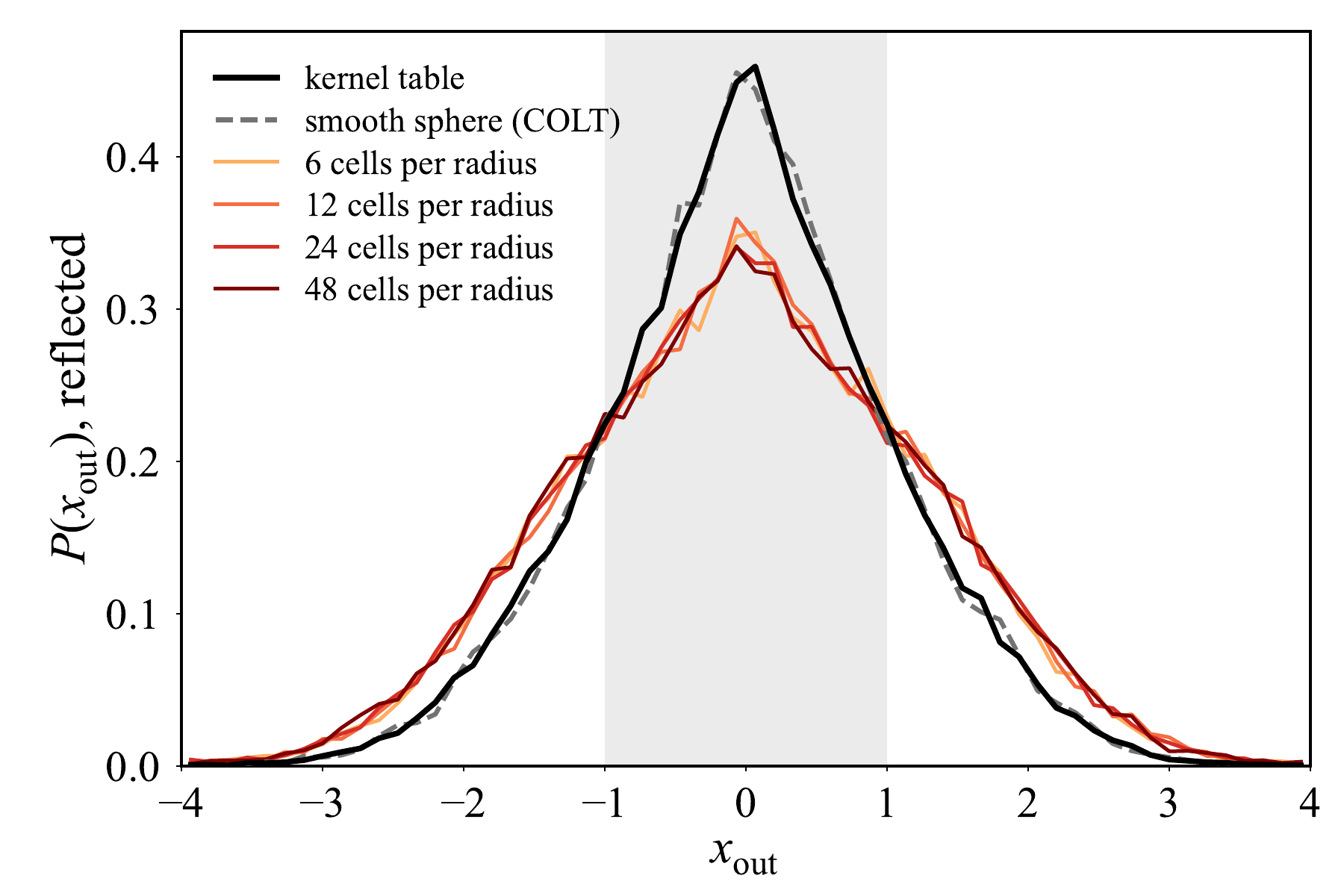}
\caption{Reflected frequency distribution for a sphere with
$\tau_0=10^5$, illuminated at line center and grazing incidence
($b=0.9$). The kernel and exact \textsc{colt} calculations for a
smooth sphere agree. Cartesian representations with 6--48 cells
per radius produce a different line-center profile, with an
18\% smaller fraction of reflected photons within $|x|<1$
(shaded). The discrepancy persists at all four resolutions.}
\label{fig:sphere_res}
\end{figure}

We illuminate a single sphere with $\tau_0=10^5$ at line center and grazing incidence ($b=0.9$). Figure~\ref{fig:sphere_res} compares exact transport through a smooth sphere with Cartesian representations at 6--48 cells per radius. The Cartesian spheres reflect about 29\% more photons, and an 18\% smaller fraction of the reflected photons emerges within one Doppler width of line center. Remarkably, these differences persist at every resolution tested.

The reason is the extremely short mean free path of line-center photons. Even at the finest resolution, it is about 2000 times smaller than the grid scale. Each staircase step therefore acts as an optically thick reflecting wall. Photons can leave one step only to enter another. In the line wings, where the mean free path is longer, the Cartesian calculation converges to the smooth-sphere result by 24 cells per radius.



This test shows that the surface geometry alone changes transport near line center. Comparisons between smooth-sphere kernels and gridded references therefore cannot isolate errors of the kernel, which is why \S\ref{sec:randsphere} tests the chaining on a field of cube cells.

\section{Accuracy between table nodes}
\label{app:accuracy}

The cube table samples a finite set of optical depths, incident frequencies, angles, and entry positions, at one temperature, and each photon uses the nearest table node. This approximation generally preserves the global spectra and escape times in our hydrodynamic tests, but scattering counts are more sensitive. We examine these errors at three levels: the entire grids, single clump crossings, and individual cells of the halo.

\begin{figure*}
\centering
\includegraphics[width=\textwidth]{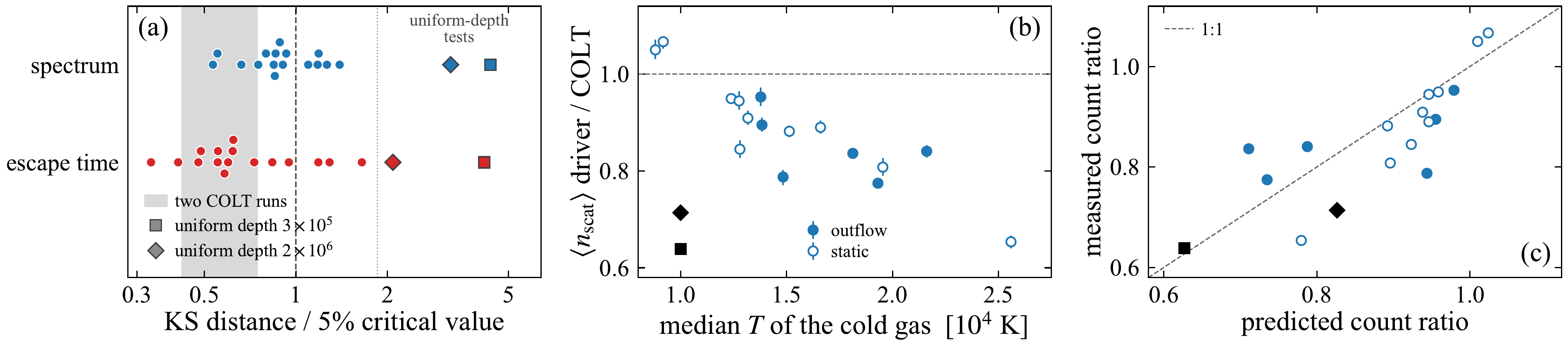}
\caption{Accuracy of the cube kernel on 16 randomly generated
grids. The median cold-cell optical depths span $10^3$ to
$3\times10^5$, temperatures span $0.8$--$3.5\times10^4\,{\rm K}$,
cold-gas filling fractions span 0.1--0.4, and outflow speeds
reach $100\kms$.
(a) The dots show the KS distances for the emergent spectra and escape times, normalized by the 5\% significance threshold (dashed line). The band shows the range between independent exact
\textsc{colt} runs. (b) Mean scattering-count ratio against
cold-gas temperature. (c) Measured versus predicted count
ratios; the dashed line marks equality. Squares and diamonds
show two additional uniform-depth tests, at
$\tau_0=3\times10^5$ and $2\times10^6$. Every cold cell in these tests has the same optical depth, between two table nodes or above the last one, so the lookup errors all have the same sign and do not cancel.}
\label{fig:ensemble}
\end{figure*}

\medskip
\noindent\textbf{Random grids.}
We first test the cube kernel on 16 randomly generated versions of the cube field of \S\ref{sec:randsphere}. For each grid, we draw a cold-gas filling fraction uniformly between 0.1 and 0.4 and a median cold-cell optical depth log-uniformly between $10^3$ and $3\times10^5$. Cell optical depths scatter lognormally about this median. The gas temperature is drawn log-uniformly between 0.8 and $3.5\times10^4$~K. With probability one half, a grid also receives the outflow of \S\ref{sec:movingresults}, with $v_{\max}$ drawn between 25 and 100\kms. The emergent spectra and escape-time distributions generally agree with exact \textsc{colt} (Fig.~\ref{fig:ensemble}a).

The agreement breaks down in two additional tests where every cold cell has the same optical depth, either between table nodes or above the table limit. In these cases, lookup errors accumulate coherently rather than averaging out across cells.

Scattering counts show larger errors, especially in warmer gas (Fig.~\ref{fig:ensemble}b). The tables are constructed at $10^4\,{\rm K}$, but are applied at other temperatures by matching $a\tau_0$. This often selects a shallower optical-depth node, reducing the scattering count. The count bias can largely be predicted from the optical depth of the selected node (Fig.~\ref{fig:ensemble}c), with a median difference of about 5\% between predicted and measured count ratios.

\medskip
\noindent\textbf{Individual crossings.}
Global agreement can hide errors in individual cells. We therefore compare 180 cube-kernel crossings against independent exact \textsc{colt} calculations, varying optical depth, incident frequency, angle, and temperature.

\begin{figure*}
\centering
\includegraphics[width=\textwidth]{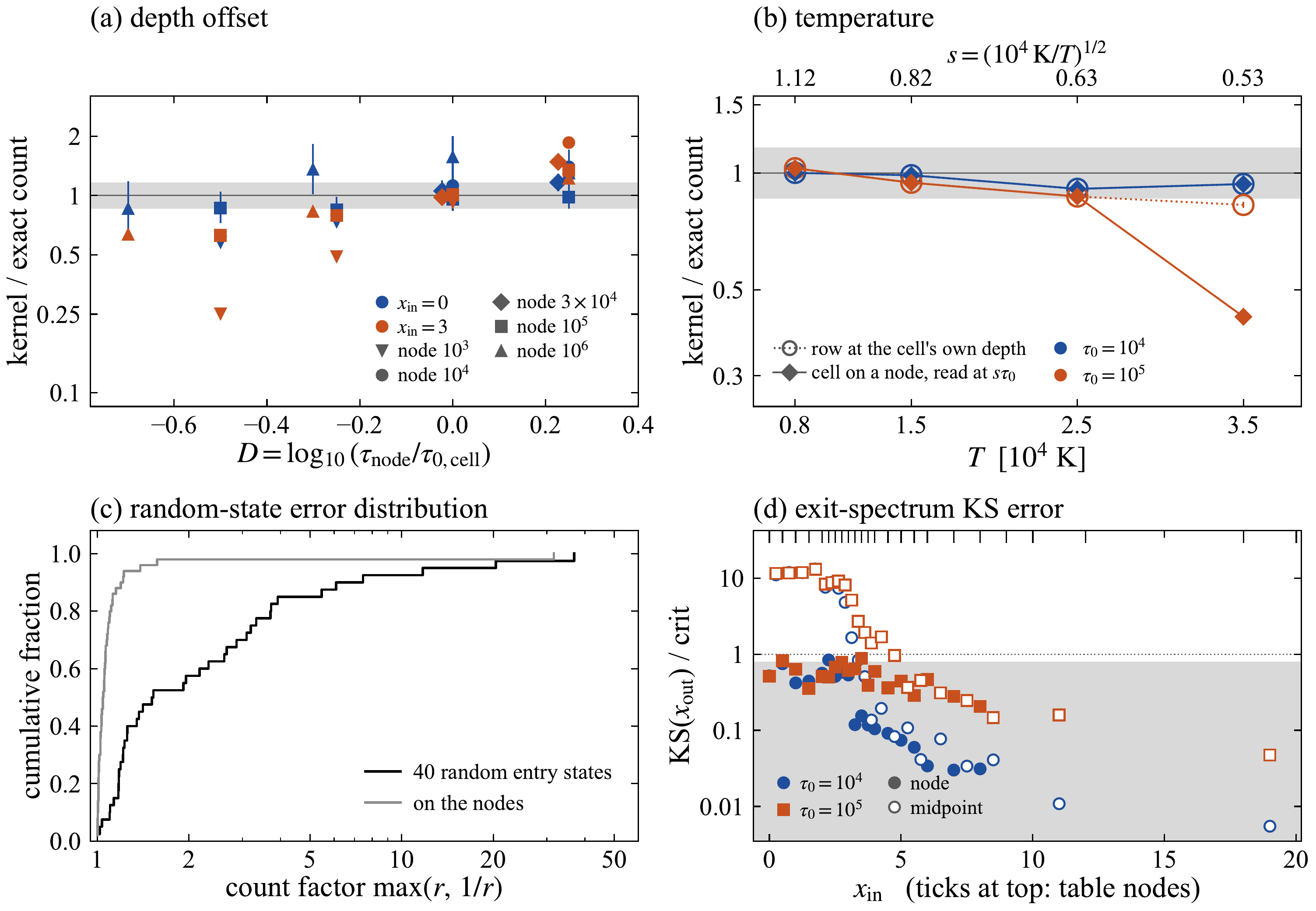}
\caption{Cube-kernel accuracy for individual crossings, compared
with independent exact \textsc{colt} calculations.
(a) Mean scattering-count ratio versus the optical-depth offset
$D=\log_{10}(\tau_{0,\rm node}/\tau_{0,\rm cell})$.
(b) Scattering-count ratio against temperature. Open circles
show sampling at the cell's own optical depth; filled diamonds
show the temperature-rescaled nearest-node lookup used by the
driver.
(c) Cumulative distribution of scattering-count error factors
for random incident states and states on table nodes.
(d) Exit-frequency KS distance against incident frequency.
Filled markers show table nodes; open markers show midpoints
between nodes. The grey band marks the 90th percentile of
on-node errors, and the dotted line marks the 5\% KS threshold.}
\label{fig:maxerr}
\end{figure*}

When the incident conditions match the table nodes, the crossing statistics agree well. Between nodes, the scattering count depends strongly on the optical depth selected: shallower nodes underestimate the count, while deeper nodes overestimate it (Fig.~\ref{fig:maxerr}a). The temperature rescaling can amplify this error (panel b). At the warmest tested conditions, the scattering-count underestimate reaches over 50\%.

Errors are also larger for arbitrary incident states than for states on the table nodes (panel c). The exit-frequency distribution is particularly sensitive near line center, where small changes in incident frequency can significantly alter the crossing statistics (panel d). These errors reflect the finite resolution of the lookup table.

\begin{figure}
\centering
\includegraphics[width=\columnwidth]{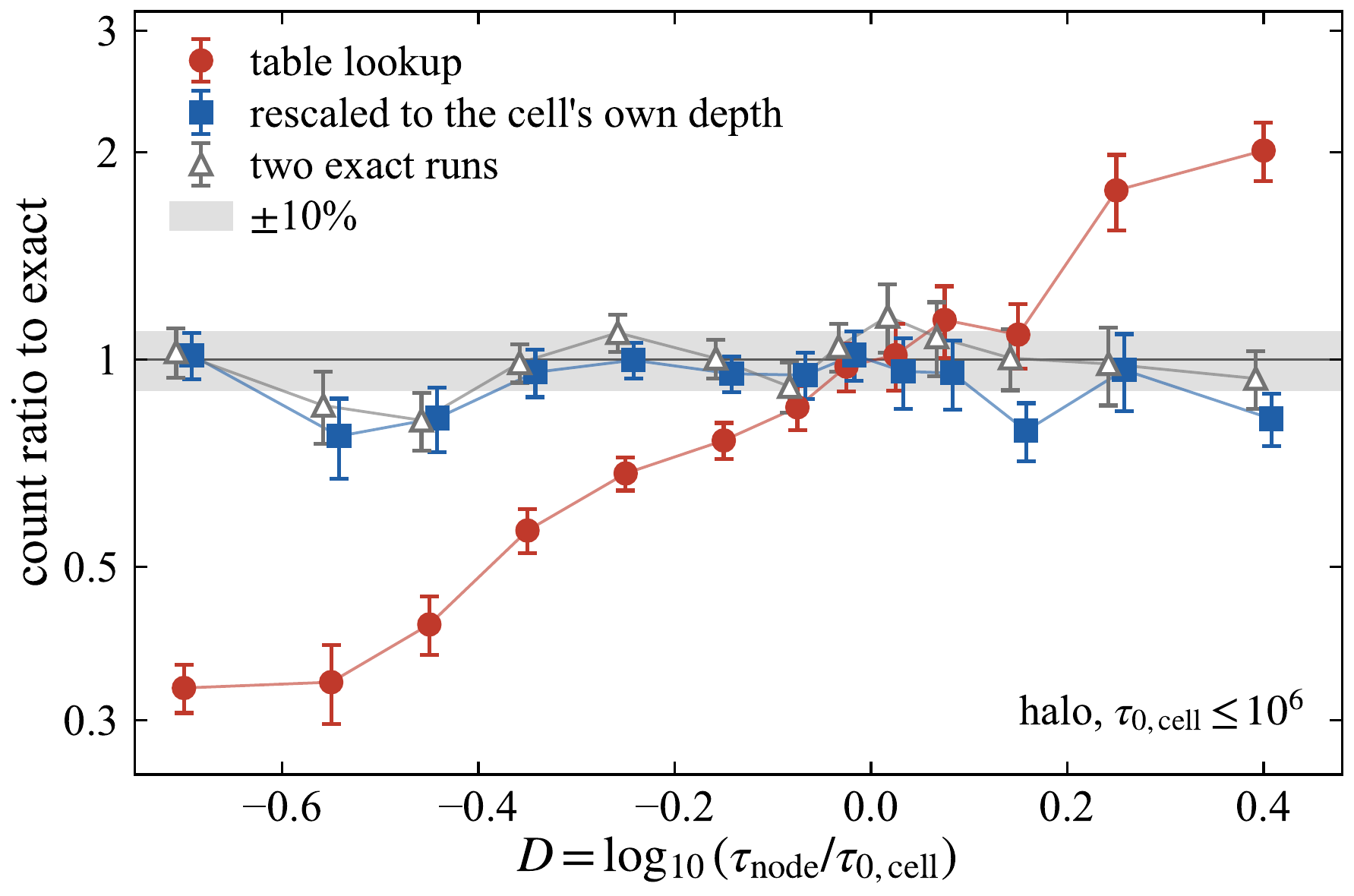}
\caption{Scattering-count accuracy in individual halo cells
versus the optical-depth offset
$D=\log_{10}(\tau_{0,\rm node}/\tau_{0,\rm cell})$.
Red points show the kernel lookup used in our calculations. Blue points
show counts rescaled to the cell's physical optical depth.
Grey triangles compare two independent exact \textsc{colt}
runs. The shaded band marks $\pm10\%$. Only cells with
$\tau_{0,\rm cell}\leq10^6$ are included.}
\label{fig:owndepth}
\end{figure}

\medskip
\noindent\textbf{Individual simulation cells.}
The same lookup errors appear in the cosmological halo. Figure~\ref{fig:owndepth} shows that cells assigned shallower table nodes receive too few scatterings, while those assigned deeper nodes receive too many.

We test a correction that multiplies each drawn scattering count by $m(\tau_{0,{\rm cell}})/m(\tau_{\rm node})$, where $m(\tau)$ is the table's mean count for the photon's entry frequency and angle, interpolated as a power law between the nodes that bracket the cell's own optical depth. This removes most of the systematic bias within the table range. However, it increases the statistical scatter and requires unreliable extrapolation for cells above the table limit of $\tau_0=10^6$. We therefore do not apply it in the present calculations.

\medskip
\noindent\textbf{When do errors average out?}
Why do the simulations reproduce global transport statistics
despite the large errors in some individual crossings between
table nodes? The tests in Fig.~\ref{fig:ensemble} suggest that
this agreement is not fortuitous. The emergent spectra and
escape-time distributions are generally well reproduced across
16 randomly generated grids spanning a wide range of optical
depths, temperatures, cold-gas filling fractions, and velocities.
Scattering counts show larger systematic errors, particularly
in warmer gas, but much of this bias can be understood from
the optical depths selected by the lookup.

There is reason to expect integrated quantities to be more
accurate than individual crossings. For example, rounding
the optical depth to the nearest table node can either
overestimate or underestimate the mean number of scatterings.
If the encounter distribution and the crossing statistics
vary smoothly between nodes, errors on either side of a
node tend to cancel to leading order. Similar cancellation
can occur for other kernel parameters and transport quantities.

In our simulations, photons sample a broad range of entry
conditions, with approximately equal numbers of draws selecting
optical-depth nodes above and below the depth used for the lookup.
This favors cancellation but does not guarantee it, since some
encounters contribute far more scatterings than others.
Systematic errors, such as those introduced by temperature
rescaling, need not cancel, and errors in the photon exit
state can affect subsequent encounters. Indeed, the uniform-depth
tests in Fig.~\ref{fig:ensemble} demonstrate that errors can
accumulate when photons consistently sample the same part of
the interval between nodes, or when the required optical depths
lie beyond the table limits.

The accuracy of a kernel calculation therefore depends not
only on the accuracy of individual kernel draws, but also
on how the kernel table is sampled in a particular application.
For new applications, convergence with respect to the spacing
of the kernel nodes should be assessed, much as one tests
convergence with spatial resolution in hydrodynamical simulations.
A pilot exact-transport calculation could identify which
entry conditions are most frequently sampled and which
contribute most to the quantities of interest. The table
could then be refined where accurate crossing statistics
matter most, rather than uniformly across the entire
parameter space. Such targeted refinement, together with
explicit temperature dependence and interpolation between
nodes, should improve accuracy and reduce reliance on error
cancellation. This will be particularly important for
applications requiring accurate local scattering rates,
such as \lya pumping.

\end{document}